\documentclass[11pt]{article} 
\usepackage[a4paper, margin=1.25in]{geometry} 
\usepackage[usenames,dvipsnames,svgnames,x11names]{xcolor}

\usepackage[T1]{fontenc} %
\usepackage[normalem]{ulem} %

\newcommand{\takeaway}[1]{%
\par\vspace{0.3\baselineskip}%
\noindent \fbox{%
\parbox{\dimexpr\columnwidth-2\fboxsep-2\fboxrule\relax}{%
\emph{#1}%
}%
}%
\par\vspace{0.2\baselineskip}%
}

\newcommand{\delc}[1]{ {\textcolor{gray} {\sout{#1}} }}
\renewcommand{\delc}[1]{}

\usepackage[nocompress]{cite}

\usepackage{balance}
\usepackage{listings}

\lstdefinelanguage{XML}
{
basicstyle=\ttfamily\footnotesize,
  morestring=[b]",
  moredelim=[s][\bfseries\color{Maroon}]{<}{\ },
  moredelim=[s][\bfseries\color{Maroon}]{</}{>},
  moredelim=[l][\bfseries\color{Maroon}]{/>},
  moredelim=[l][\bfseries\color{Maroon}]{>},
  morecomment=[s]{<?}{?>},
  morecomment=[s]{<!-}{->},
  commentstyle=\color{gray},
  stringstyle=\color{blue},
  identifierstyle=\color{red}
}

\usepackage{moreverb}

\usepackage[nounderscore]{syntax}

\usepackage{graphicx}
\graphicspath{{./arxiv_figures/}}
\DeclareGraphicsExtensions{.pdf}

\usepackage[cmex10]{amsmath}
\usepackage{amssymb}
\usepackage{mathtools}
\usepackage{amsthm}
\usepackage{amsfonts}

\usepackage{forest}
\usetikzlibrary{positioning,fit,arrows.meta,backgrounds}
\newtheorem{proposition}{Proposition}

\usepackage{subfig} %

\usepackage{algorithmicx}
\usepackage{algpseudocode}
\usepackage[ruled]{algorithm}
\definecolor{light-gray}{gray}{0.75}
\algrenewcommand{\algorithmiccomment}[1]{\hskip3em{{\footnotesize \textcolor{light-gray}{$\blacktriangleright$}}} #1}

\usepackage{multirow} %
\usepackage{rotating} %
\usepackage{booktabs} %
\usepackage{colortbl} %
\usepackage{tablefootnote} %

\usepackage[pdftex,colorlinks=true,urlcolor=blue,citecolor=blue]{hyperref}

\usepackage{xspace}

\usepackage{enumitem}

\newcommand{\XF}{XFaaS\xspace}

\usepackage{blindtext}

\usepackage{comment}

\definecolor{codegreen}{rgb}{0,0.6,0}
\definecolor{codegray}{rgb}{0.5,0.5,0.5}
\definecolor{codepurple}{rgb}{0.58,0,0.82}
\definecolor{backcolour}{rgb}{0.95,0.95,0.92}

\lstdefinestyle{pythoncode}{
  backgroundcolor=\color{backcolour}, 
  commentstyle=\color{codegreen},
  keywordstyle=\color{magenta},
  numberstyle=\tiny\color{codegray},
  stringstyle=\color{codepurple},
  basicstyle=\ttfamily\footnotesize,
  breakatwhitespace=false,         
  breaklines=true,                 
  captionpos=b,                    
  keepspaces=true,                 
  numbers=left,                    
  numbersep=5pt,                  
  showspaces=false,                
  showstringspaces=false,
  showtabs=false,                  
  tabsize=2
}

\colorlet{punct}{red!60!black}
\definecolor{background}{HTML}{EEEEEE}
\definecolor{delim}{RGB}{20,105,176}
\colorlet{numb}{codegreen}
\lstdefinelanguage{json}{
basicstyle=\ttfamily\footnotesize,
  breakatwhitespace=false,         
  breaklines=true,                 
  captionpos=b,                    
  keepspaces=true,                 
  numbers=left,                    
  numbersep=5pt,                  
  showspaces=false,                
  showstringspaces=false,
  showtabs=false,                  
  tabsize=2,
  backgroundcolor=\color{backcolour},
  string=[s]{"}{"},
    comment=[l]{:\ "},
    morecomment=[l]{:"},
    literate=
     *{0}{{{\color{numb}0}}}{1}
      {1}{{{\color{numb}1}}}{1}
      {2}{{{\color{numb}2}}}{1}
      {3}{{{\color{numb}3}}}{1}
      {4}{{{\color{numb}4}}}{1}
      {5}{{{\color{numb}5}}}{1}
      {6}{{{\color{numb}6}}}{1}
      {7}{{{\color{numb}7}}}{1}
      {8}{{{\color{numb}8}}}{1}
      {9}{{{\color{numb}9}}}{1}
      {\{}{{{\color{magenta}{\{}}}}{1}
      {\}}{{{\color{magenta}{\}}}}}{1}
      {[}{{{\color{magenta}{[}}}}{1}
      {]}{{{\color{magenta}{]}}}}{1},
}

\begin{document}

\title{\huge \XF: Cost- and Latency-Aware Placement and Fusion of FaaS Workflows across Public Clouds}
\author{
Varad Kulkarni$^{1}$, Aakash Khochare$^{2}$,
Tuhin Khare$^{3}$ and
Yogesh Simmhan$^{1}$
\thanks{A short version of this paper appeared as ``XFaaS: Cross-platform Orchestration of FaaS Workflows on Hybrid Clouds'', in the Proceedings of the \textit{IEEE/ACM 23rd International Symposium on Cluster, Cloud and Internet Computing (CCGrid)}, 2023, DOI: 10.1109/CCGrid57682.2023.00053} 
\\~\\
\textit{$^{1}$~Indian Institute of Science, Bangalore 560012 India}\\
\textit{$^{2}$~Microsoft M365 Research, India}\\
\textit{$^{3}$~Georgia Institute of Technology, USA}
\\~\\
\texttt{varadk@iisc.ac.in, simmhan@iisc.ac.in}
}
\date{}

\maketitle

\begin{abstract}
Functions as a Service (FaaS) simplifies the deployment and elastic execution of cloud applications, but provider-specific function and workflow interfaces limit application portability across public clouds. Further, differences in function execution, workflow orchestration, payload limits, and pricing make it non-trivial to determine where the functions of a workflow should execute.
We present \textit{\XF}, a system that compiles a provider-independent FaaS workflow into provider-native sub-workflows and automatically generates the wrappers, queues, and connector functions required to execute it across public clouds. \XF models a workflow as an ordered sequence of admissible Directed Acyclic Graph (DAG) segments and uses a Dynamic Programming (DP) algorithm to find the minimum-latency placement of $N$ segments across $K$ provider-region deployment targets in $\mathcal{O}(NK^2)$ time. An additional, budget-aware DP jointly selects admissible function fusions and placements in $\mathcal{O}(N^2K^2T)$ time.
We implement \XF for AWS Lambda with Step Functions and Azure Functions with Durable Functions, and evaluate it using four XFBench workflows across two cloud providers and five regions. The 283 evaluated configurations cover different payload sizes, static request rates, dynamic request traces, placement alternatives, fusion choices and planner-scaling experiments. Compared with the placement-only DP baseline, joint fusion and placement reduce end-to-end latency by up to $\approx82.5\%$ and modeled per-invocation cost by up to $\approx99.9\%$, with mean reductions of $\approx55\%$ and $\approx48\%$, respectively, across the measured fusion configurations.
The \XF abstractions also provide an extensible foundation for emerging quantum--classical and agentic FaaS workflows.

\end{abstract}

\section{Introduction}%

\subsection{Motivation} 
Functions as a Service (FaaS) is increasingly used to construct event-driven cloud applications from independently deployable functions~\cite{fox:wosc:2017,castro2019rise}. A cloud provider packages, executes, and elastically scales each function on demand, while charging for its invocations and resource usage. Providers also offer workflow services, such as AWS Step Functions and Azure Durable Functions, that compose FaaS functions into Directed Acyclic Graphs (DAGs). This programming model reduces the operational effort required to deploy applications with variable demand.
FaaS is also emerging as an elastic deployment model for agentic applications, where LLM-driven agents and tool services form long-running, iterative workflows~\cite{agentfaas-ipdpsw,xfagent}.

However, public-cloud FaaS and workflow services expose provider-specific programming, deployment, and execution models. \textit{Porting} a workflow to another provider can require changes to function handlers, workflow descriptions, dependency packaging, message transports and monitoring logic. Splitting and executing one workflow \textit{across providers} requires coordination to transfer intermediate data and trigger downstream functions. Such capabilities can help avoid provider lock-in, exploit heterogeneous cloud resources, and enforce user-specified data-locality and placement policies.

\subsection{Gaps} 
Portability alone does not determine an effective multi-cloud deployment. Public FaaS workflow \textit{runtimes differ} in their function execution time, inter-function coordination overhead, payload limits, elasticity and billing mechanisms~\cite{kulkarni2025faaschar,xfbench}. E.g., a provider who executes a compute-intensive function faster may still incur higher orchestration overhead for workflows with many short or parallel functions. Conversely, moving a function to a faster provider may not be beneficial when the cross-cloud transfer time exceeds the drop in execution time.

\textit{Function fusion} introduces a related cost--latency trade-off. Executing consecutive functions inside one (auto-generated) FaaS function can avoid inter-function communication and workflow-state transitions~\cite{wisefuse2022,mahgoub2022orion}. But fusion may serialize parallel tasks, increase the memory needed for the fused function, and reduce failure isolation. \textit{Placement and fusion decisions} should therefore account for the workflow structure and the execution, communication and billing behavior of each deployment target.

Existing platforms and tools provide portable deployment of \textit{individual functions} or automate provider-specific infrastructure~\cite{ristov2022godeploy,rodrigues2022quickfaas,terraform,serverless}. Recent systems also consider \textit{federated serverless} services and \textit{workflow scheduling} across heterogeneous cloud or edge--cloud resources~\cite{larcher2024baasless,zhu2024workflow,szalay2023realtimefaas}. However, these concerns remain fragmented across portability, scheduling and platform-specific workflow optimization. In particular, there is a need to compile a portable FaaS workflow into provider-native sub-workflows while jointly selecting its cross-cloud placement and function fusions.

\subsection{Approach} 
We present \textbf{\XF}, a system for deploying and optimizing FaaS workflows across public clouds. \XF compiles a provider-independent workflow into one or more provider-native sub-workflows and generates the wrappers, queues and connector functions required to execute them across deployment targets. Given an ordered set of $N$ admissible workflow segments and $K$ provider-region deployment targets, \XF uses an exact DP algorithm to find the minimum-latency placement in $\mathcal{O}(NK^2)$ time.
This is further extended to another optimal DP algorithm that jointly performs function fusion and placement in $\mathcal{O}(N^2K^2T)$ time.

We implement \XF for AWS Lambda with Step Functions and Azure Functions with Durable Functions, the two popular public cloud providers. We evaluate it using four XFBench workflows across 283 configurations covering single- and multi-region deployments, payload sizes, static and dynamic request rates, fusion alternatives and planner-scaling experiments~\cite{xfbench}. The results identify when heterogeneous placement and fusion improve latency and modeled execution cost, and when communication, orchestration, or memory overheads outweigh their benefits. 
The peak improvements are $\approx82.5\%$ in latency for the Graph workflow with a large payload and $\approx99.9\%$ in modeled cost for the Math workflow with a small payload.
For single-region cross-cloud placement, the placement DP improves observed latency by up to $\approx28.4\%$ relative to the single-cut baseline for the Image workflow with a medium payload.
In the multi-region experiments, the planner selects one regional target rather than partitioning a workflow across regions because the measured inter-region overhead outweighs the placement benefit.

\subsection{Contribution}
We make the following specific contributions in this article: \begin{enumerate}[leftmargin=*,label=\arabic*)] 
\item \textit{Cross-cloud workflow compilation and deployment.} We present \textit{\XF}, which compiles a provider-independent FaaS workflow into provider-native AWS Step Functions and Azure Durable Functions deployments. It generates provider-specific wrappers, workflow definitions, telemetry code and the queue connectors required to execute adjacent workflow segments across providers (Sec.~\ref{sec:arch}).

\item \textit{Dynamic programming for multi-target placement.} We formulate placement over an ordered set of admissible workflow segments and develop an \textit{optimal Dynamic Programming (DP) algorithm} that assigns $N$ segments to $K$ provider-region deployment targets in $\mathcal{O}(NK^2)$ time. 
This algorithm supports multiple sub-DAGs and providers/regions while retaining polynomial planning complexity (Sec.~\ref{sec:placement}). 

\item \textit{Joint, budget-aware function fusion and placement.} We extend this to a further optimal DP algorithm that jointly selects valid function fusion and deployment targets with a user-defined budget ($T$) in $\mathcal{O}(N^2K^2T)$ time.
It accounts for the communication and workflow transitions eliminated by fusion, together with the resulting execution-time and memory-cost changes (Sec.~\ref{sec:joint-fusion-placement}).

\item \textit{Multi-cloud and multi-region evaluation.} 
We evaluate the two algorithms using four XFBench~\cite{xfbench} workflows and 283 configurations across AWS and Azure in five geographic regions, with clients in three regions.
The experiments vary payload sizes, static and dynamic request rates, placement and fusion alternatives, and planner scalability, and identify both the benefits and limitations of cross-cloud placement and function fusion (Sec.~\ref{sec:results}).
\end{enumerate}
Besides these, we discuss background and related work in \S~\ref{sec:related}, present our conclusions in \S~\ref{sec:conclude}, and offer additional details in the Appendix. \XF is open-sourced at \url{https://github.com/dream-lab/XFaaS}.

A preliminary version of this work appeared at IEEE CCGrid~\cite{xfaas-ccgrid}. That article introduced the portable deployment framework, a two-sub-DAG placement heuristic, and a greedy fusion method.
This article develops two optimal DP algorithms for placement across multiple ($\geq 1$) provider-region targets and a budget-aware joint fusion extension, while retaining polynomial planning complexity.
The system extensions add automated Netherite configuration and support for asynchronous nodes that invoke and resume from external services. 
The empirical evaluation expands from two workflows in one geographically proximate AWS--Azure setting to four XFBench workflows, five geographic regions, multiple workload classes, joint fusion and placement alternatives, and planner-scaling experiments. The appendix retains selected results from the preliminary article where they provide complementary evidence.

\section{Background and Related Work}
\label{sec:related}
\label{sec:bg}

\subsection{Public-Cloud FaaS Workflow Platforms}

\textit{AWS Lambda} and \textit{Azure Functions} execute user-defined functions using provider-managed resources, while AWS Step Functions and Azure Durable Functions compose these functions into workflows ~\cite{aws-lambda,aws-step-functions,azure-functions, azure-durable-functions}. Both support sequential and parallel workflow structures, but differ in their programming model, resource allocation, orchestration mechanism, payload handling and billing behavior. These differences influence the execution latency and cost of a workflow and motivate placement decisions at the granularity of workflow segments.

Table~\ref{tab:platform-comparison} summarizes the platform properties relevant to \XF. \textit{AWS Step Functions} describes a workflow declaratively using Amazon States Language and invokes Lambda functions as task states.\textit{ Azure Durable Functions} uses a code-based orchestrator and a record--replay execution model to coordinate activity functions ~\cite{burckhardt2021durable}. Its default storage provider persists the orchestration state using Azure Storage, while Netherite uses Event Hubs and partitioned storage to reduce coordination overhead ~\cite{burckhardt2022netherite}. The \XF evaluation uses the more recent Netherite for Azure, unless stated otherwise. 

\begin{table}[t] \centering 
\caption{Properties of the public-cloud FaaS workflow platforms evaluated with \XF.}
\label{tab:platform-comparison} 
\footnotesize 
\setlength{\tabcolsep}{1.5pt} %
\begin{tabular}{p{0.23\columnwidth}| p{0.35\columnwidth} p{0.35\columnwidth}} \toprule \textbf{Property} & \textbf{AWS} & \textbf{Azure} \\ \midrule 
FaaS runtime & Lambda & Functions \\ Workflow engine & Step Functions & Durable Functions \\ \hline
Workflow model & Declarative state machine & Code-based orchestrator \\ 
Coordination & Provider-managed state transitions & Record--replay over a storage provider \\ \hline
Function resources & User-selected memory tier; compute allocation scales with memory & Resources managed by the selected Functions hosting plan \\ \hline
Payload handling & Workflow-state payload limits apply & Storage provider persists orchestration state and large intermediate data \\ \hline
Evaluated backend & Step Functions Standard Workflows & Durable Functions with Netherite \\ \hline
Principal measured behavior & Lower coordination overhead for several short and parallel stages in the evaluated configurations & Lower execution time for several compute-intensive stages in the evaluated configurations \\
\bottomrule 
\end{tabular} \end{table}

Our recent characterization presents a detailed comparison of these platforms across workflow structure, payload size, request rate, latency and cost~\cite{kulkarni2025faaschar}. We use that study as the key source for platform characterization and cost modeling used in this article.

\subsection{Serverless Workflow Portability and Federation}

The lack of a common programming and deployment model remains a barrier to moving serverless and FaaS applications across providers~\cite{fox:wosc:2017,castro2019rise}. The Cloud Native Computing Foundation (CNCF) Serverless Workflow specification defines a portable workflow description, with implementations based on systems such as Synapse, EventMesh and Kogito~\cite{serverless:cncf:2018,synapse,eventmesh,kogito}. Kubernetes-based systems, including Knative and Argo Workflows, similarly provide portable function or workflow abstractions for environments where the underlying container platform can be controlled~\cite{knative,argo}. In contrast, \XF targets provider-managed public FaaS and workflow services, whose function interfaces, workflow languages, deployment tools and runtime behavior differ across providers.

GoDeploy separates a function into provider-independent logic and provider-specific handlers to support deployment across federated FaaS platforms~\cite{ristov2022godeploy}. QuickFaaS defines a common object-oriented abstraction for deploying Java functions across FaaS providers~\cite{rodrigues2022quickfaas}. Terraform and the Serverless Framework automate the provisioning of provider-specific cloud resources~\cite{terraform,serverless}. These systems simplify function or infrastructure portability, but do not generate the complete provider-native workflow definitions and cross-cloud connectors needed to execute different segments of one workflow across public-cloud FaaS engines.

Apache Airflow~\cite{airflow} can orchestrate tasks that execute across heterogeneous cloud environments, using centrally managed scheduling and worker infrastructure.
This differs from \XF, which compiles workflow segments into provider-native FaaS workflow engines and retains their managed scaling and per-invocation billing models.
Airflow does not provide \XF's model-driven compilation, placement and function-fusion optimization for provider-native FaaS workflows.
In contrast, \XF generates native orchestration code for each supported FaaS engine and uses provider-specific latency and cost profiles to select workflow-segment placement and fusion.

BaaSLess provides a uniform software development kit and scheduling framework for workflows that access federated Backend-as-a-Service offerings across AWS and Google Cloud ~\cite{larcher2024baasless}. It demonstrates the performance and cost benefits of selecting among federated cloud services. \XF addresses a complementary problem: it compiles user-defined functions and their DAG into provider-native FaaS workflow deployments, generates the required cross-target connectors, and jointly selects function fusion and segment placement across provider-region targets.

Federated function fabrics such as FuncX support the portable invocation of functions across scientific computing resources ~\cite{chard2020funcx}. Other systems use serverless functions alone or combine them with virtual machines and high-performance computing resources to execute scientific workflows ~\cite{works2016,jiang2017serverless,malawski2020serverless, roy2022mashup}. These systems primarily target scientific execution environments or hybrid FaaS--VM resource selection. In contrast, \XF uses the native workflow engines and billing models of public-cloud FaaS platforms.

\subsection{Workflow Benchmarks, Characterization and Scheduling}

Prior studies characterize individual FaaS platforms, including their execution time, cold-start behavior, resource allocation, and scalability~\cite{maissen2020faasdom, mahmoudi2020performance,ustiugov2021benchmarking}. SeBS-Flow extends such benchmarking to serverless workflows and enables consistent comparisons across several platforms~\cite{sebsflow}. Our XFBench provides cross-cloud workflow benchmarks with diverse DAG structures, functions, payloads and request patterns~\cite{xfbench}. We use four XFBench workflows to evaluate \XF, while the detailed AWS and Azure characterization and cost models are taken from our complementary study~\cite{kulkarni2025faaschar}.

Workflow scheduling has also been studied for serverless, cloud, and edge--cloud environments. Majewski et al.\ schedule scientific workflows on serverless resources, while Zhu et al.\ use graph representations and online reinforcement learning to adapt workflow scheduling to dynamic edge--cloud workloads ~\cite{zhu2024workflow,majewski2021algorithms}. These approaches assign tasks to heterogeneous resources but do not address the compilation of one portable FaaS workflow into multiple provider-native workflow deployments. \XF instead optimizes over a set of viable workflow segments, and generates the sub-workflows and cross-cloud connectors required to enact the selected optimal placement.

\subsection{Optimizing Serverless Workflow Execution}
Serverless workflows incur overheads from function initialization, workflow coordination, and indirect data exchange. Xanadu mitigates cascading cold starts by predicting and prewarming downstream functions, while FaaSCache and FaaSLight improve container or application reuse ~\cite{daw2020xanadu,faascache,faaslight}. These techniques are complementary to \XF: they improve function startup within a platform, whereas \XF selects the provider-region target and fusion structure for each admissible workflow segment.

SONIC selects data-passing mechanisms for chained serverless applications, and FaaSFlow reduces centralized scheduling and inter-function data-transfer overheads ~\cite{mahgoub2021sonic,faasflow}. FaastLane executes functions as threads within one process to replace external data transfers with in-memory communication~\cite{kotni2021faastlane}. SONIC, FaaSFlow, and FaastLane rely on control over data movement, scheduling or worker execution that is generally unavailable to users of provider-managed public FaaS services. In contrast, \XF operates over developer-facing FaaS services and generates deployments for native cloud workflow engines.

\begin{figure*}[t] \centering 
\includegraphics[width=0.8\textwidth]{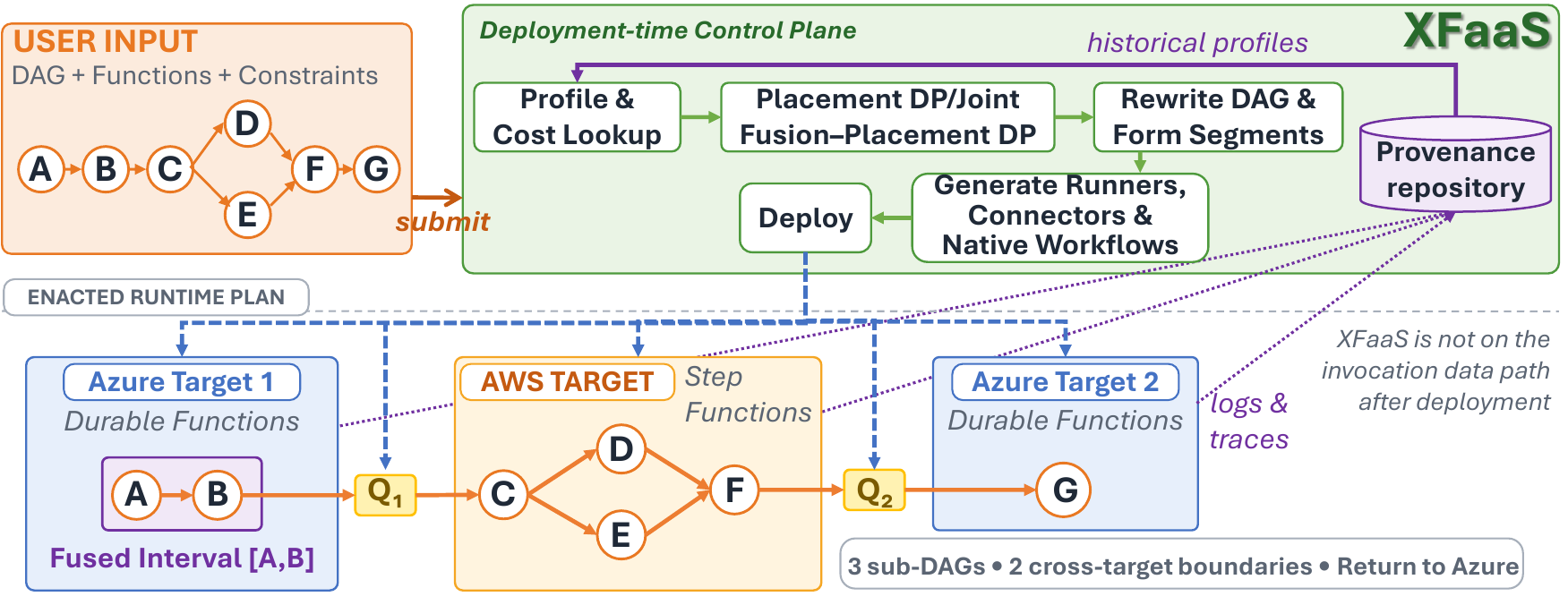} 
 \caption{\XF architecture and an illustrative enacted plan. The
 deployment-time control plane profiles eligible targets, applies either
 the placement DP or the joint fusion--placement DP, rewrites the DAG,
 and generates provider-native sub-workflows. The illustrated plan
 fuses the linear functions $A$ and $B$ and deploys three sub-DAGs using
 an Azure--AWS--Azure placement. Queue connectors enact cross-target
 boundaries, while telemetry follows a separate path to the provenance
 repository. \XF is not on the workflow's runtime data path after
 deployment.}
\label{fig:xfaas:arch} 
\end{figure*}

Function fusion and bundling reduce orchestration and communication overheads by combining multiple workflow functions. WiseFuse applies DAG transformations using workload characterization, while Orion jointly considers function sizing, bundling, and prewarming ~\cite{wisefuse2022,mahgoub2022orion}. These systems primarily optimize function sizing, bundling or communication within one serverless platform. In contrast, \XF jointly selects admissible fusions and placements across provider-region deployment targets using platform-specific latency and cost models. The resulting optimization accounts for workflow transitions eliminated by fusion, cross-target transfer latency, and changes to the execution latency and modeled cost of fused functions.

Recent work also decomposes LLM-driven agentic applications into FaaS workflow stages~\cite{agentfaas-ipdpsw}. XFAGENT builds on \XF to compile iterative LangGraph workflows and FaaS-hosted MCP services for AWS and Azure~\cite{xfagent}.

\textit{Summary.~~} 
Prior work has separately addressed portable function deployment, federated service selection, workflow scheduling, platform characterization and function fusion. \XF combines these concerns for provider-managed public-cloud FaaS workflows: it compiles a portable DAG into provider-native sub-workflows, generates the connectors needed to enact a multi-target placement, and uses two optimal DP algorithms for placement and joint fusion optimization.

\section{\XF System Design}
\label{sec:arch}

\XF provides a cloud provider-independent programming and deployment layer for FaaS workflows, with current support for AWS and Azure. Fig.~\ref{fig:xfaas:arch} shows its architecture. A user submits a \textit{workflow DAG} and its \textit{function implementations} to the \XF service. Our \textit{planner} selects the function fusions and provider-region placement, after which our \textit{compiler} generates and deploys provider-native sub-workflows. \textit{Native cloud workflow engines} coordinate functions within each deployment target, while \XF-generated \textit{queue connectors} transfer intermediate data between targets. \XF is therefore not on the runtime invocation path after deployment.

\subsection{System Model and Scope} \label{sec:system-model}
A \textit{workflow} is a DAG, $G=(V,E)$, where each vertex $v\in V$ is a FaaS function and each edge $(u,v)\in E$ represents a data dependency. A \textit{source function} receives the workflow input, and a \textit{sink function} produces its output. A function with multiple outgoing edges \textit{duplicates} its output along each edge. A function with multiple incoming edges executes after \textit{receiving all outputs} of its predecessors and is passed their payloads as a list.

A \textit{deployment target} identifies a cloud provider, region, native workflow engine and relevant runtime configuration. The current implementation supports \textit{AWS Lambda with Step Functions} and \textit{Azure Functions with Durable Functions}. User functions are written in Python and are assumed to be \textit{stateless} and free of externally visible side effects. This assumption allows \XF to change function boundaries through fusion without altering application-visible state. Arbitrary fusion or partitioning across parallel branches is not currently supported; the placement points lie along a \textit{linear spine} of the workflow. However, a workflow may be partitioned into more than two sub-DAGs along this spine and may return to a previously selected provider, e.g., an Azure--AWS--Azure placement is valid (and sometimes the optimal).

A user may also \textit{pin} a function to a deployment target to encode resource availability or data-locality requirements; \XF treats these as \textit{placement constraints}.
The planner enforces payload-size limits during optimization: placements and AWS-side transfers are marked infeasible when intermediate data exceed $256$~KB (AWS Step Functions state limit), and transfers into Azure (only during multi-cloud ingress into Azure) are marked infeasible when they exceed $64$~KB (Azure queue ingress limit).

\subsection{Portable Functions and Workflow Description} \label{sec:portable-model}

\XF exposes a common function interface: 
\begin{center} \texttt{function(XFaaSObject) $\rightarrow$ XFaaSObject}. \end{center}

The \texttt{XFaaSObject} contains the function payload, workflow invocation metadata and the provider-specific base path for packaged dependencies. Besides this, a \textit{join function} receives an \texttt{XFaaSListObject}, which provides the payloads produced by its predecessors. These interfaces isolate user logic from provider-specific request, event, and queue-message objects, enabling the same function implementation to be compiled for either supported platform.

The \textit{workflow DAG} is specified using JSON. Each \textit{node} identifies the function name, source path, entry point, expected memory requirement and an optional placement constraint. The \textit{edge list} defines its data dependencies. Function source files, package dependencies, models and other read-only resources are supplied in a workflow archive. The full schema and examples are provided with the artifact.

\subsection{Compilation and Deployment} \label{sec:deployment}

\XF compiles and deploys a workflow in four phases. 

\subsubsection{Planning} The planner profiles or retrieves the expected execution latency, output size, and execution cost of each function for the eligible deployment targets. It then applies either the placement-only DP or the joint fusion--placement DP described in Sec.~\ref{sec:optimization}. The output is a rewritten DAG, its division into one or more sub-DAGs, and the deployment target assigned to each sub-DAG. 

\subsubsection{Function generation and packaging} For each function, \XF generates a \textit{provider-specific runner} that unmarshals a native event into an \texttt{XFaaSObject}, invokes the user function, and marshals its output for the native workflow engine. The runner also records execution timestamps and propagates the workflow invocation identifier. For each selected fusion interval, \XF generates one composite function that invokes the constituent function logic sequentially and packages their dependencies together before provider-specific compilation. 

\subsubsection{Workflow generation} For each sub-DAG, the compiler generates a native workflow definition: Amazon States Language for AWS Step Functions or Python orchestrator code for Azure Durable Functions. The native workflow engine manages intra-target scheduling, parallel branches, state transitions, and provider-defined retry behavior.

\subsubsection{Resource deployment} \XF uses the provider Command-Line Interfaces (CLI) and service APIs to deploy the generated functions and workflow definitions, provision their supporting resources, and return the workflow invocation endpoint. After deployment, workflow invocations execute entirely through the native provider services and generated connectors; the \XF planner is not on the runtime data path.

\subsection{Extending \XF to Additional Providers} \label{sec:provider-extension} 
The \XF design is not specific to AWS and Azure, although these are the two providers we currently implement. Adding another public-cloud or private-cloud FaaS platform requires a provider adapter with four components: (i) A runner template that translates native invocation and response objects to and from \texttt{XFaaSObject}; (ii) A workflow compiler that translates an \XF sub-DAG into the provider's native workflow representation; (iii) Deployment and resource-management routines for provisioning functions, workflows, queues, permissions and cross-target connectors; and (iv) A telemetry adapter that exports function and workflow timestamps to the \XF provenance schema. The provider must also be profiled to estimate function-execution latency, intra-platform coordination latency, directional cross-target transfer latency, and execution cost for the placement and fusion algorithms. These additions do not change the provider-independent workflow interface or the DP formulation; they add a new deployment target, its compiler and deployment adapters, and its measured model parameters.

\subsection{Cross-Target Execution} \label{sec:cross-cloud}

An edge whose source and destination functions are assigned to different deployment targets forms a \textit{sub-DAG boundary}. For each such boundary, \XF provisions a queue at the destination cloud region and generates two connector functions: (i) A \textit{push connector} at the source serializes the upstream output and publishes it to the queue, and (ii) A \textit{trigger connector} at the destination consumes the message and starts or resumes the downstream sub-workflow. This mechanism also supports placements with multiple boundaries, including those that return to an earlier provider.

The queue-based boundary makes cross-target communication asynchronous and decouples the two native workflow engines. Each message carries the workflow invocation identifier and the intermediate payload required by the downstream segment. We do not provide any specialized message delivery semantics and leave it to the native provider defaults.

\subsection{Monitoring and Provenance} \label{sec:provenance}

The generated runners automatically attach \textit{telemetry metadata} to the workflow invocation as it passes through the DAG. This metadata includes the invocation identifier, workflow start time, function start and end times, and timestamps at cross-target boundaries. At the workflow sink, the runner publishes the collected record to a queue consumed by the \XF \textit{provenance service}. The service stores the invocation record together with the submitted DAG, the rewritten DAG after fusion and the selected deployment plan.

These records support workflow monitoring and supply profiles for later placement and fusion decisions. Since cross-target timestamps may be recorded on different hosts with clock skews, the evaluation measures end-to-end latency at the client boundary; stage-level timestamps are used for diagnostics and profiling rather than as the primary cross-cloud latency measure.

\subsection{Azure Backends and Asynchronous Nodes} \label{sec:features}

Azure Durable Functions supports alternative storage providers for persisting orchestration state. We extend the conference version of \XF, which used the default Durable Functions storage provider, with automated support for the more recent \textit{Netherite}~\cite{burckhardt2022netherite}. This automation includes the creation of the required Event Hubs resources and generation of the Durable Functions configuration. 
Unless stated otherwise, the Azure experiments in this article use Netherite.

Some workflow functions submit work to an external service and receive the result later, as in hybrid quantum--classical workflows ~\cite{ccgrid-quantum}. \XF allows such a node to be marked as \textit{asynchronous} in the workflow description. The generated wrapper submits the external operation, tracks its job identifier, and resumes the downstream workflow after completion using configurable fixed-interval polling or exponential backoff. This preserves the provider-independent DAG while hiding the provider-specific orchestration code required for the wait and resume operations. 

These extension mechanisms have also enabled domain-specific systems: QXFaaS uses asynchronous nodes for hybrid quantum--classical workflows~\cite{ccgrid-quantum}, while XFAGENT extends \XF with conditional loops, agent hyperparameters, and FaaS-hosted MCP services for multi-cloud agentic workflows~\cite{agentfaas-ipdpsw,xfagent}.

In our preliminary evaluations, general-purpose code-generation tools can generate individual wrappers but did not reliably produce these complete cross-cloud integrations.

\section{Placement and Fusion Optimization} \label{sec:optimization} \label{sec:fusion} \label{sec:placement}

\begin{table}[t] \centering 
\caption{Principal optimization notation.} \label{tab:notation} \footnotesize \setlength{\tabcolsep}{3pt} 
\begin{tabular}{p{0.19\columnwidth} p{0.73\columnwidth}} \toprule 
\textbf{Symbol} & \textbf{Meaning} \\ \midrule 
$P_i$, $N$ & Admissible ordered workflow unit and number of units \\ 
$C_k$, $K$ & Deployment target and number of eligible targets \\ 
$L_{i,k}$ & Latency of unit $P_i$ on target $C_k$ \\
$D_{i,j,k}$ & Boundary latency into $P_i$ from target $C_j$ to $C_k$ \\ 
$L^F_{a,b,k}$ & Latency of fused interval $[a,b]$ on $C_k$ \\ 
$B^F_{a,b,k}$ & Modeled cost of fused interval $[a,b]$ on $C_k$ \\ 
$T$, $\Delta$ & Discretized budget and monetary unit \\ \bottomrule 
\end{tabular} 
\end{table}

The \XF planner decides how a workflow should be divided into sub-DAGs, where each sub-DAG should execute, and whether consecutive functions should be fused. These decisions are coupled. Placing compute-intensive functions on a faster deployment target can reduce their execution latency, but may introduce cross-target data-transfer overheads. Similarly, fusion removes workflow transitions and intermediate data transfers, but may increase the memory and execution cost of the resulting function. We formulate two optimization problems over the supported ordered-segment model: placement over a fixed sequence of valid workflow segments, and joint fusion and placement under a cost budget.

\subsection{Optimization Inputs and Assumptions} \label{sec:optimization-inputs}

Let $G=(V,E)$ denote the user-submitted workflow DAG. The current implementation identifies an ordered sequence of $N$ admissible units, $P=\langle P_1,\ldots,P_N\rangle$, along a linear spine of $G$. An admissible unit may encapsulate a task-parallel sub-DAG, but partition and fusion boundaries do not cut through its parallel branches. Consequently, \XF first identifies an admissible ordered segmentation of the DAG, after which the algorithms optimize its placement and fusion; they do not enumerate arbitrary DAG partitions.

Let $\mathcal{C}=\{C_1,\ldots,C_K\}$ denote the available deployment targets. A target identifies the cloud provider, region, workflow engine, and relevant runtime configuration (Sec.~\ref{sec:system-model}). A placement may use the same target in non-consecutive parts of a workflow. Therefore, \XF can generate more than two sub-DAGs, including placements such as Azure--AWS--Azure.

For each unit $P_i$ and target $C_k$, the planner estimates its execution latency and cost. It also estimates the boundary latency between consecutive units, including either a native workflow transition when they execute on the same target or a queue-mediated transfer when they execute on different targets. These estimates are obtained from prior executions or platform-specific profiles (Sec.~\ref{sec:cost-latency-models}).

A function may be pinned to a subset of deployment targets. We enforce such constraints by marking placements on other targets as infeasible. 
The planner similarly excludes choices that violate the payload constraints of the evaluated native workflow and cross-target connector configurations (Sec.~\ref{sec:system-model}).

\begin{figure}[t] \centering 
\begin{tikzpicture}[ font=\footnotesize, node distance=6mm, unit/.style={ draw, 
rounded corners=1pt, 
minimum width=0.72cm, 
minimum height=0.44cm, 
inner sep=1.5pt, 
align=center
}, 
fused/.style={ 
draw, 
rounded corners=1pt, 
minimum width=1.65cm, 
minimum height=0.44cm, 
inner sep=1.5pt, 
fill=gray!15, 
align=center 
}, 
target/.style={ draw, dashed, rounded corners=2pt, inner sep=3pt }, 
flow/.style={ -{Latex[length=1.5mm]}, line width=0.45pt }, 
boundary/.style={ -{Latex[length=1.5mm]}, line width=0.55pt, dashed }, 
label/.style={ font=\scriptsize, align=center } ] %
\node[unit] (p1) {$P_1$}; 
\node[unit, right=of p1] (p2) {$P_2$}; 
\node[unit, right=of p2] (p3) {$P_3$}; 
\node[unit, right=of p3] (p4) {$P_4$}; 
\draw[flow] (p1) -- (p2); 
\draw[flow] (p2) -- (p3); 
\draw[flow] (p3) -- (p4); 
\node[label, left=1.5mm of p1] {Input\\units}; 
\node[label, above=1mm of p1] {$C_A$}; 
\node[label, above=1mm of p2] {$C_B$}; \node[label, above=1mm of p3] {$C_B$}; \node[label, above=1mm of p4] {$C_A$}; %
\node[unit, below=9mm of p1] (s1) {$P_1$}; 
\node[fused, below=9mm of $(p2)!0.5!(p3)$] (s2) {$F(P_2,P_3)$}; 
\node[unit, below=9mm of p4] (s3) {$P_4$}; 
\draw[->, thin, gray] (p1.south) -- (s1.north); 
\draw[->, thin, gray] ($(p2.south)!0.5!(p3.south)$) -- (s2.north); 
\draw[->, thin, gray] (p4.south) -- (s3.north); %
\draw[boundary] (s1) -- node[above, label] {queue} (s2); 
\draw[boundary] (s2) -- node[above, label] {queue} (s3); %
\begin{scope}[on background layer] 
\node[target, fit=(s1), label={[label]below:$C_A$: sub-DAG 1}] (ca1) {}; 
\node[target, fit=(s2), label={[label]below:$C_B$: sub-DAG 2}] (cb) {}; 
\node[target, fit=(s3), label={[label]below:$C_A$: sub-DAG 3}] (ca2) {}; 
\end{scope} 
\node[label, left=1.5mm of s1] {Deployed\\plan}; 
\end{tikzpicture} 
\caption{Illustrative joint fusion and placement plan. The assignment $\langle C_A,C_B,C_B,C_A\rangle$ produces three sub-DAGs and two cross-target boundaries. Since $[P_2,P_3]$ is an admissible fusion interval, the joint DP replaces it with the fused function $F(P_2,P_3)$ on $C_B$. The final sub-DAG returns to target $C_A$.} \label{fig:placement-fusion-example} 
\end{figure}
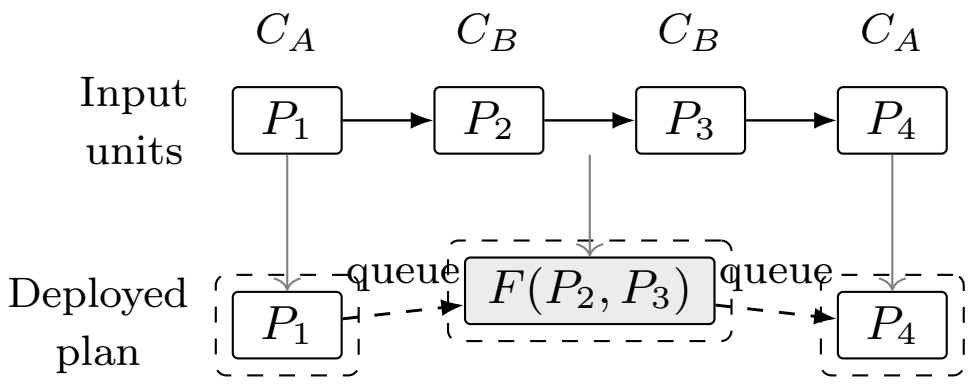

Fig.~\ref{fig:placement-fusion-example} illustrates the optimization space. For four ordered units $P=\langle P_1,P_2,P_3,P_4\rangle$, the placement $\langle C_A,C_B,C_B,C_A\rangle$ produces three maximal sub-DAGs: $\langle P_1\rangle$ on $C_A$, $\langle P_2,P_3\rangle$ on $C_B$, and $\langle P_4\rangle$ on $C_A$. If $[P_2,P_3]$ is an admissible fusion interval, the joint DP may replace it with one fused function. Thus, a plan may contain multiple cross-target boundaries and may return to a previously selected deployment target.

\subsection{Placement-Only Dynamic Program} \label{sec:placement-dp}

We first consider placement without changing the submitted function boundaries. Let $L_{i,k}$ denote the estimated latency of executing unit $P_i$ on target $C_k$, including its internal function execution and intra-target coordination. Let $D_{i,j,k}$ denote the boundary latency after $P_{i-1}$ when $P_{i-1}$ executes on $C_j$ and $P_i$ executes on $C_k$. When $j=k$, this term captures the native workflow transition between the units. When $j\neq k$, it captures serialization, queueing, network transfer, and destination-trigger overheads.

The objective is to find a mapping $f:\{1,\ldots,N\}\rightarrow\{1,\ldots,K\}$ that minimizes:
\begin{equation} \label{eq:placement-objective} 
\mathcal{L}(f) = \sum_{i=1}^{N} L_{i,f(i)} + \sum_{i=2}^{N} D_{i,f(i-1),f(i)} . 
\end{equation}

Algorithm~\ref{alg:dp-placement} solves this problem using dynamic programming. The state $\mathrm{DP}[i,k]$ stores the minimum estimated latency for executing units $P_1,\ldots,P_i$ when $P_i$ is placed on target $C_k$. Its recurrence is:
\begin{equation} \label{eq:placement-recurrence} 
\mathrm{DP}[i,k] = L_{i,k} + \min_{1\leq j\leq K} \left\{ \mathrm{DP}[i-1,j] + D_{i,j,k} \right\}. 
\end{equation}

\begin{algorithm}[t] \small 
\caption{Placement-only dynamic program} \label{alg:dp-placement} 
\begin{algorithmic}[1] 
\Function{Place}{$P,\mathcal{C},L,D$} 
\State $N\gets |P|$; $K\gets|\mathcal{C}|$ 
\State Initialize $\mathrm{DP}[1\ldots N,1\ldots K]\gets\infty$ 
\State Initialize $\mathrm{Parent}[1\ldots N,1\ldots K]\gets\bot$ 
\For{$k\gets1$ to $K$} \If{$P_1$ can execute on $C_k$} 
\State $\mathrm{DP}[1,k]\gets L_{1,k}$ 
\EndIf 
\EndFor 
\For{$i\gets2$ to $N$} 
\For{$k\gets1$ to $K$} 
\If{$P_i$ can execute on $C_k$} 
\For{$j\gets1$ to $K$} \State $q\gets\mathrm{DP}[i-1,j]+D_{i,j,k}+L_{i,k}$ 
\If{$q<\mathrm{DP}[i,k]$} \State $\mathrm{DP}[i,k]\gets q$ 
\State $\mathrm{Parent}[i,k]\gets j$ 
\EndIf 
\EndFor 
\EndIf 
\EndFor 
\EndFor 
\State $k^*\gets\arg\min_k\mathrm{DP}[N,k]$ 
\State \Return placement reconstructed from $\mathrm{Parent}$ 
\EndFunction 
\end{algorithmic} 
\end{algorithm}

The algorithm evaluates all pairs of consecutive targets for each unit, giving a time complexity of $\mathcal{O}(NK^2)$ and a space complexity of $\mathcal{O}(NK)$. It is exact for the ordered-unit placement problem in Eq.~\ref{eq:placement-objective}; this guarantee does not extend to selecting an arbitrary partition of the original DAG.

\begin{proposition} \label{prop:placement-optimal} 
Given an ordered sequence of admissible units, eligible deployment targets, and fixed latency estimates $L$ and $D$, Algorithm~\ref{alg:dp-placement} returns a minimum-latency feasible placement under the specified constraints.
\end{proposition} 
\begin{proof} For $i=1$, $\mathrm{DP}[1,k]=L_{1,k}$ is optimal for every feasible target $C_k$. Assume that every state for the prefix $P_1,\ldots,P_{i-1}$ is optimal. Any feasible placement ending with $P_i$ on $C_k$ must place $P_{i-1}$ on some target $C_j$ and incur $\mathrm{DP}[i-1,j]+D_{i,j,k}+L_{i,k}$. The recurrence considers every such $C_j$ and selects the minimum. Thus, by induction, every $\mathrm{DP}[i,k]$ is optimal, and minimizing over the final target returns an optimal feasible placement. 
\end{proof}

\subsection{Joint Fusion and Placement} \label{sec:joint-fusion-placement}

The second algorithm jointly selects function fusions and deployment targets. An admissible fusion interval is a contiguous sequence $P_a,\ldots,P_b$ of sequential units whose execution within one generated function preserves their data dependencies and excludes cuts through task-parallel sub-DAGs. The current implementation considers fusion only along the supported linear spine and does not fuse across arbitrary parallel branches.

For a fused interval $[a,b]$ on target $C_k$, let $L^{F}_{a,b,k}$ and $B^{F}_{a,b,k}$ denote its estimated latency and cost, respectively. The current model estimates its execution latency as the sum of the constituent function latencies: 
\begin{equation} \label{eq:fused-latency} 
L^{F}_{a,b,k} = \sum_{i=a}^{b} L^{\mathrm{exec}}_{i,k}, 
\end{equation}
since intermediate workflow transitions within the fused interval are eliminated. Its memory requirement is:
\begin{equation} \label{eq:fused-memory} 
M^{F}_{a,b} = \max_{a\leq i\leq b} M_i . 
\end{equation}

The cost model uses $M^{F}_{a,b}$, the fused execution latency, and the provider-specific billing rules. Fusion may therefore reduce cost by eliminating workflow transitions, or increase it when a high-memory function raises the billing tier for the full fused execution.

The optimization minimizes estimated end-to-end latency while requiring the modeled workflow cost to remain within a user-specified budget $B$. We discretize monetary cost using the unit $\Delta=10^{-6}$~USD and represent the budget using at most $T=1000$ states:
\begin{equation} \label{eq:budget-discretization} 
T = \min\left( 1000, \left\lfloor \frac{B}{\Delta} \right\rfloor \right). 
\end{equation}

The cap of 1,000 units covers the modeled per-invocation cost range of the evaluated workflows while bounding the planner's time and space requirements.

Let $\mathrm{FDP}[i,k,t]$ denote the minimum latency for executing units $P_1,\ldots,P_i$, where the final fused or unfused interval ends at $P_i$, executes on target $C_k$, and the complete prefix incurs exactly $t$ discrete cost units. For every possible start $a$ of the final interval and every preceding target $C_j$, the recurrence considers:
\begin{equation} \label{eq:fusion-recurrence} 
\begin{split} 
\mathrm{FDP}[i,k,t] = \min_{\substack{1\leq a\leq i,\,1\leq j\leq K\\ 
b_{a,i,k}\leq t}} \big\{& \mathrm{FDP}[a-1,j,t-b_{a,i,k}] \\ 
&+ D_{a,j,k} + L^{F}_{a,i,k} \big\}, 
\end{split} 
\end{equation}
where $b_{a,i,k}$ is the discretized cost of executing the interval $[a,i]$ on $C_k$. For $a=1$, the predecessor term and boundary latency are zero. Intervals that are not valid fusion candidates, violate a placement constraint, or exceed a provider limit are excluded from the recurrence (assigned infinite cost).

\begin{algorithm}[t] \small \caption{Joint fusion and placement dynamic program} \label{alg:dp-fusion-placement} 
\begin{algorithmic}[1] 
\Function{FuseAndPlace}{$P,\mathcal{C},L^F,B^F,D,T$} 
\State $N\gets|P|$; $K\gets|\mathcal{C}|$ 
\State Initialize $\mathrm{FDP}[0\ldots N,1\ldots K,0\ldots T] \gets\infty$ 
\State Initialize $\mathrm{Parent}\gets\bot$ 
\State $\mathrm{FDP}[0,k,0]\gets0$ for all $k$ 
\For{$i\gets1$ to $N$} 
\For{$a\gets1$ to $i$} 
\For{$k\gets1$ to $K$} 
\If{$[a,i]$ is admissible on $C_k$} 
\State $b\gets\Call{Discretize}{B^F_{a,i,k}}$ 
\For{$j\gets1$ to $K$} 
\For{$t\gets b$ to $T$} 
\State $d\gets0$ if $a=1$, else $D_{a,j,k}$ 
\State $q\gets\mathrm{FDP}[a-1,j,t-b] +d+L^F_{a,i,k}$ 
\If{$q<\mathrm{FDP}[i,k,t]$} 
\State $\mathrm{FDP}[i,k,t]\gets q$ 
\State $\mathrm{Parent}[i,k,t]\gets(a,j,t-b)$ 
\EndIf 
\EndFor 
\EndFor 
\EndIf 
\EndFor 
\EndFor 
\EndFor 
\State $(k^*,t^*)\gets \arg\min_{k,\,0\leq t\leq T}\mathrm{FDP}[N,k,t]$ 
\State \Return fusions and placements reconstructed from $\mathrm{Parent}$ 
\EndFunction 
\end{algorithmic} 
\end{algorithm}

The algorithm considers $\mathcal{O}(N^2)$ admissible intervals, $\mathcal{O}(K^2)$ consecutive target pairs, and $T$ budget states. Its time complexity is therefore $\mathcal{O}(N^2K^2T)$, and its space complexity is $\mathcal{O}(NKT)$ for the latency and parent states. The implementation bounds $T$ by 1,000, making the optimization tractable for the evaluated workflows.

\begin{proposition} \label{prop:fusion-placement-optimal} 
Given the admissible fusion intervals, eligible deployment targets, fixed latency and cost estimates, and discretized budget $T$, Algorithm~\ref{alg:dp-fusion-placement} returns a minimum-latency feasible fusion and placement plan for the discretized optimization problem.
\end{proposition} 
\begin{proof} 
Consider an optimal plan for the prefix ending at $P_i$, with its final fused or unfused interval $[a,i]$ placed on $C_k$. Removing this interval leaves a feasible plan for the prefix ending at $P_{a-1}$ on some target $C_j$ and with the remaining budget. If that prefix were not optimal for its state, replacing it with a lower-latency prefix would improve the complete plan, giving a contradiction. The recurrence enumerates every admissible $a$, preceding target $C_j$, current target $C_k$, and feasible budget state. It therefore includes the optimal final decision, while backtracking reconstructs the corresponding plan. 
\end{proof}

\subsection{Cost and Latency Estimation} \label{sec:cost-latency-models}
The planner obtains function execution latency, intermediate payload size, and memory requirements from prior workflow executions or platform-specific profiling. For a new deployment target, these profiles are collected through the provider adapter described in Sec.~\ref{sec:provider-extension}. Intra-target coordination and cross-target transfer latencies are estimated separately because they depend on the workflow engine, storage backend, payload size, source region, and destination region.

We use the provider-specific cost model from our detailed characterization of AWS and Azure FaaS workflows ~\cite{kulkarni2025faaschar}. It includes function execution, workflow-orchestration, and intermediate data-transfer costs. All cost results reported in this article are therefore \emph{modeled per-invocation costs}, rather than values extracted from the providers' aggregate bills. The model is parameterized for the runtime configuration used by each deployment target, including Netherite for the evaluated Azure targets. 

The selected DP plan is enacted directly by the \XF compiler. Each maximal sequence of units assigned to the same target is compiled into one provider-native sub-workflow; each change of target introduces the queue connectors described in Sec.~\ref{sec:cross-cloud}; and each selected fusion interval is replaced by one generated function before deployment. The experimental results therefore measure executions of the deployed plans rather than offline simulations of their predicted latency.

\subsection{Correctness and Modeling Boundaries} \label{sec:optimization-correctness}

The propositions establish optimality for the admissible ordered units under the supplied latency and cost estimates and, for joint optimization, the discretized budget; they do not establish optimality over arbitrary DAG partitions or unmodeled cloud behavior. Specifically, the formulation assumes additive latency across ordered units, estimates fused computation as the sum of constituent execution times, and assigns a fused function the maximum memory requirement of its constituents. It also assumes stateless functions without externally visible side effects. Provider variability, retries, cold starts, shared initialization, package-dependency interactions, and memory-dependent CPU allocation may cause observed latency or cost to differ from these estimates. We evaluate the resulting plans empirically in Sec.~\ref{sec:results}.

\section{Experimental Evaluation} \label{sec:results}
We evaluate \XF through four research questions:
\begin{itemize}[leftmargin=*,nosep] 
\item \textbf{RQ1: Placement quality.} When does placement across AWS and Azure reduce workflow latency relative to single-cut partition cloud execution? 
\item \textbf{RQ2: Regional placement.} How do the client and workflow regions affect the selected deployment plan? 
\item \textbf{RQ3: Joint optimization.} How does joint fusion and placement affect latency and modeled execution cost? 
\item \textbf{RQ4: Planner scalability.} How does planning time scale with the workflow size and number of deployment targets? 
\end{itemize}

\subsection{Experimental Methodology} \label{sec:methodology}

\subsubsection{Workflows and workloads} We use the Graph, Image, Math, and Text workflows from XFBench~\cite{xfbench}. These workflows contain different combinations of linear chains, fan-out and fan-in stages, compute-intensive functions, and intermediate payload sizes.We evaluate three payload classes (small, medium, and large) at 1 request/s, two elevated static request rates (4 and 8 requests/s) using the medium payload, and three dynamic request traces (Sawtooth, Step, and Alibaba). The exact payload sizes and trace definitions are provided with XFBench and summarized in the appendix in Sec.~\ref{app:xfbench-details}.

\begin{table}[t] \centering 
\caption{Cloud environment used in the experiments.} \label{tab:experiment-environment} 
\footnotesize 
\setlength{\tabcolsep}{3pt} 
\renewcommand{\arraystretch}{1.05} 
\begin{tabular}{p{0.20\columnwidth} p{0.34\columnwidth} p{0.36\columnwidth}} \toprule 
\textbf{Property} & \textbf{AWS} & \textbf{Azure} \\ \midrule 
FaaS & Lambda & Functions \\ 
Workflow & Step Functions & Durable Functions \\ 
Workflow backend & Standard Workflows & Netherite \\ 
Client VM & C5.4xlarge, 16 vCPUs, 32 GB & Standard D8s v3, 8 vCPUs, 32 GB \\ \hline
Single-region target & \texttt{ap-south-1} & \texttt{centralindia} \\ \hline
Multi-region Deployment Targets & \texttt{ap-south-1}, \texttt{ap-southeast-1}, \texttt{ap-southeast-2}, \texttt{eu-central-1}, \texttt{us-east-1} & \texttt{centralindia}, \texttt{southeastasia}, \texttt{australiaeast}, \texttt{germanywestcentral}, \texttt{eastus} \\ 
 \bottomrule 
\end{tabular} 
\end{table}

\subsubsection{Cloud configurations.} 
Table~\ref{tab:experiment-environment} summarizes the evaluated platforms. 
The single-region experiments use geographically proximate AWS and Azure regions in India, while the multi-region experiments consider AWS and Azure deployment targets in five geographic regions, with clients in three regions. Azure uses Netherite unless stated otherwise.

\subsubsection{Compared methods} The placement experiments compare AWS-only, Azure-only, and the placement DP from Algorithm~\ref{alg:dp-placement}. The fusion experiments compare placement-only DP, AWS-only fusion, Azure-only fusion, and the joint fusion--placement DP from Algorithm~\ref{alg:dp-fusion-placement}. All monetary values are modeled per-invocation costs obtained using the provider-specific cost model from our FaaS workflow characterization ~\cite{kulkarni2025faaschar}; they are not values extracted from aggregate cloud bills.

We define a \textit{configuration} as a unique combination of workflow, workload, deployment method and provider-region setting. The evaluation contains 283 configurations: 96 single-region placement configurations, 60 multi-region configurations, 80 fusion configurations, and 47 planner-scaling configurations. The first three groups vary the workflow, workload, and compared deployment method, while the final group varies the numbers of workflow units and deployment targets. We report end-to-end latency, modeled execution cost, and planner runtime. 

For the payload-size experiments, we run each workflow at $1$~request/s for $300$~seconds, submitting $300$ workflow invocations per configuration for the small, medium, and large XFBench payload classes. For the static request-rate experiments, we use the same $300$-second window at $1$, $4$, and $8$~requests/s, submitting $300$, $1200$, and $2400$ invocations, respectively. For the dynamic-trace experiments (Sawtooth, Step, and Alibaba), the generator follows the corresponding XFBench trace over its full duration, submitting $879$ invocations over $367$~seconds for Sawtooth, $2645$ invocations over $853$~seconds for Step, and $869$ invocations over $300$~seconds for Alibaba. An invocation is counted as \emph{completed} only if it produces the deterministic output specified by XFBench; failed, timed-out, or incorrect invocations are excluded from the latency aggregate. We report the median end-to-end latency over completed invocations in the evaluation figures. End-to-end latency is measured from the client request timestamp to workflow completion at the endpoint, using the same timing boundary for all compared deployment modes.

Several extreme workloads expose provider limits rather than planner behavior. AWS Lambda with Step Functions does not support the large XFBench payloads in our evaluation, so large-payload AWS configurations are omitted from the plots. On Azure, large-payload runs were attempted but often failed to complete within the $300$-second window: in our logs, Azure large-payload configurations completed only $0$-$40$ of $300$ submitted invocations for Image and Text (and similarly sparse counts for the other workflows). At $8$~requests/s, AWS completed at least $99\%$ of the $2400$ submitted invocations ($2382$-$2399$ per workflow), whereas Azure completed only $\approx 5\%$ ($121$ of $2400$ per workflow). We report median latency over completed invocations. For sparse-completion configurations, this median characterizes only the completed subset and is reported together with, or annotated by, its completion count.

\begin{figure}[t!]
\centering%
  \subfloat[Payload Size Varies]{
     \includegraphics[width=0.85\columnwidth]{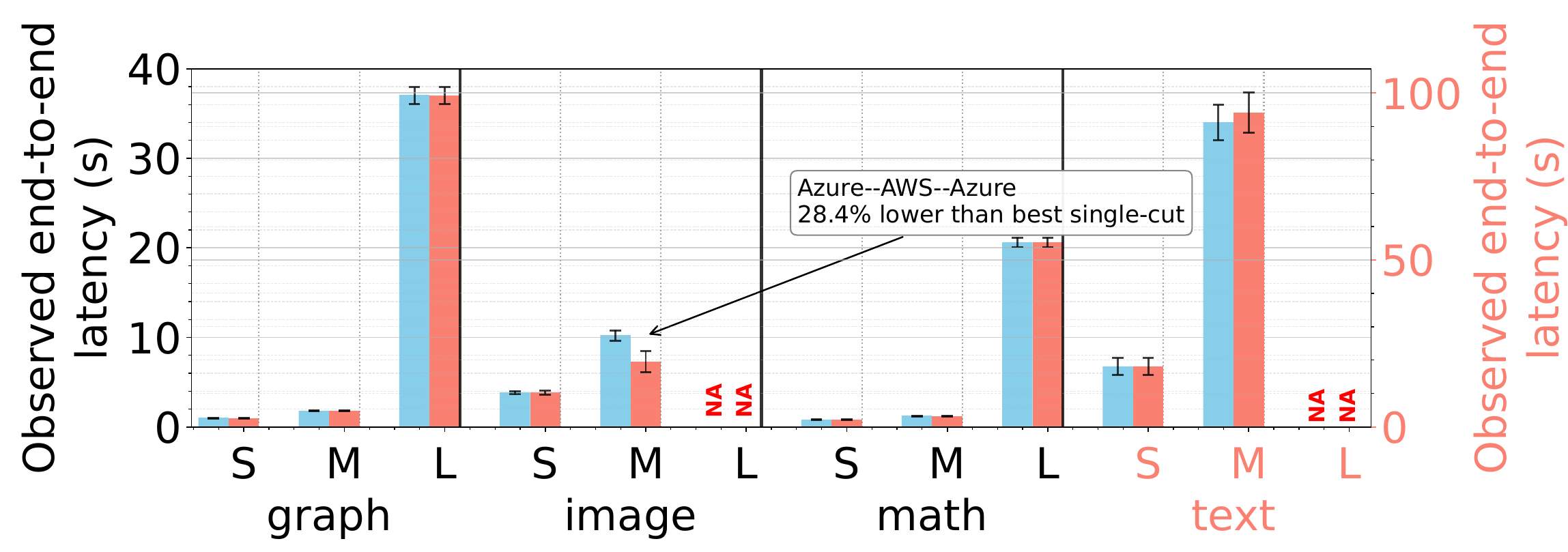}
     \label{fig:jpdc-mmc-payload}
  }\\
  \subfloat[RPS Varies]{
    \includegraphics[width=0.85\columnwidth]{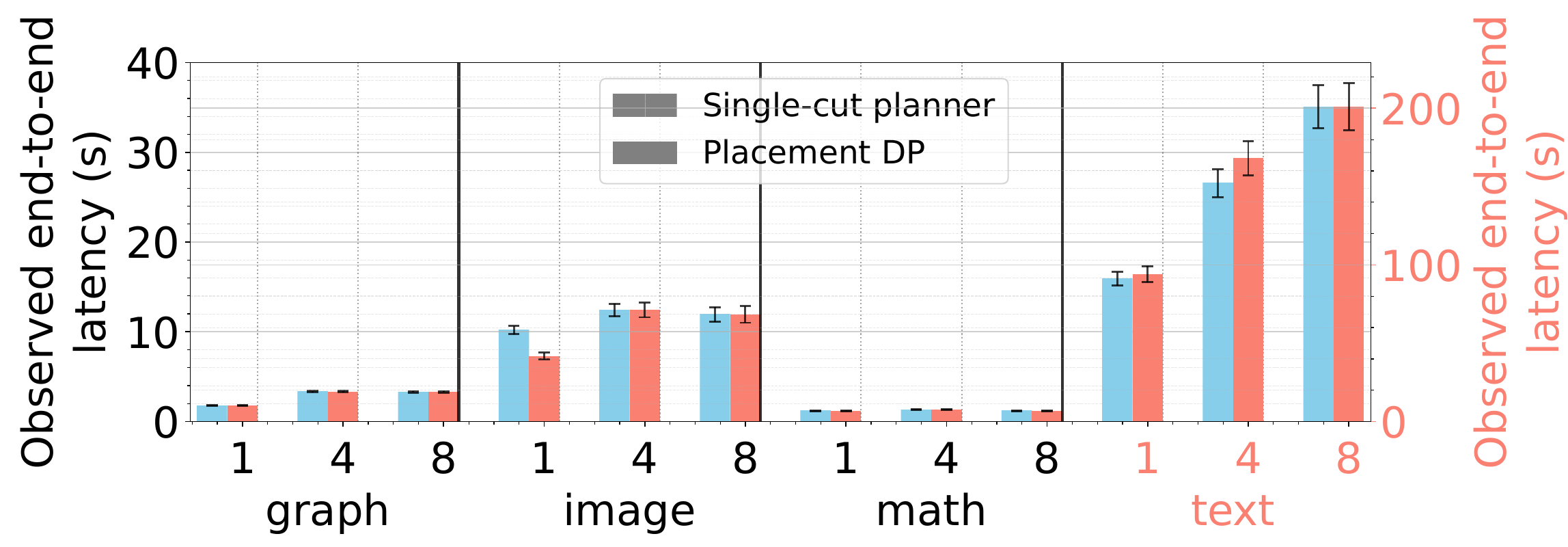}
     \label{fig:jpdc-mmc-rps}
  }\\
  \subfloat[Dynamism varies]{
    \includegraphics[width=0.95\columnwidth]{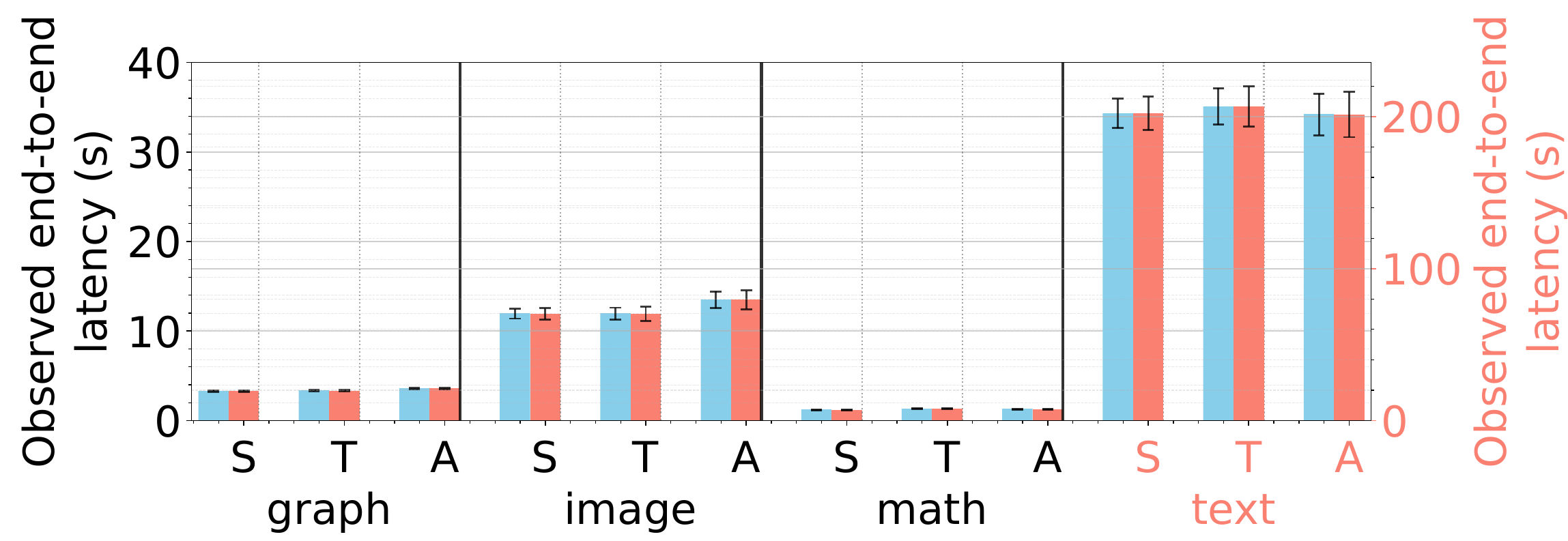}
     \label{fig:jpdc-mmc-dynamism}
  }
\caption{Observed end-to-end latency for the single-cut planner and placement DP under varying (a) payload size, (b) static request rate, and (c) dynamic request traces.}

 \label{fig:new-partitioning-single-region}

\end{figure}

\begin{figure}[t!]
\centering%
  \subfloat[Graph]{
     \includegraphics[width=0.7\columnwidth]{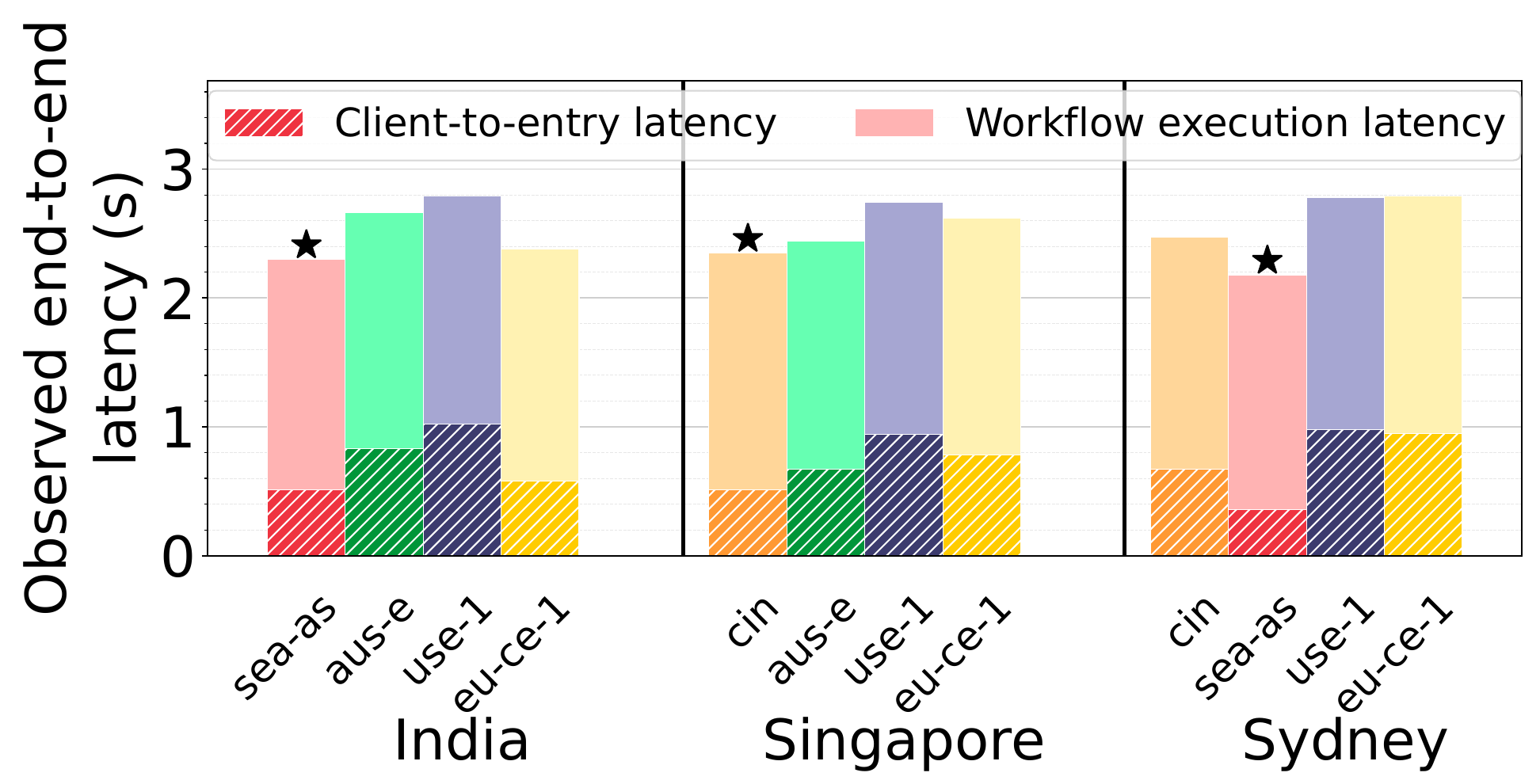}
     \label{fig:jpdc-mmc-graph}
  }\\
  \subfloat[Image]{
    \includegraphics[width=0.7\columnwidth]{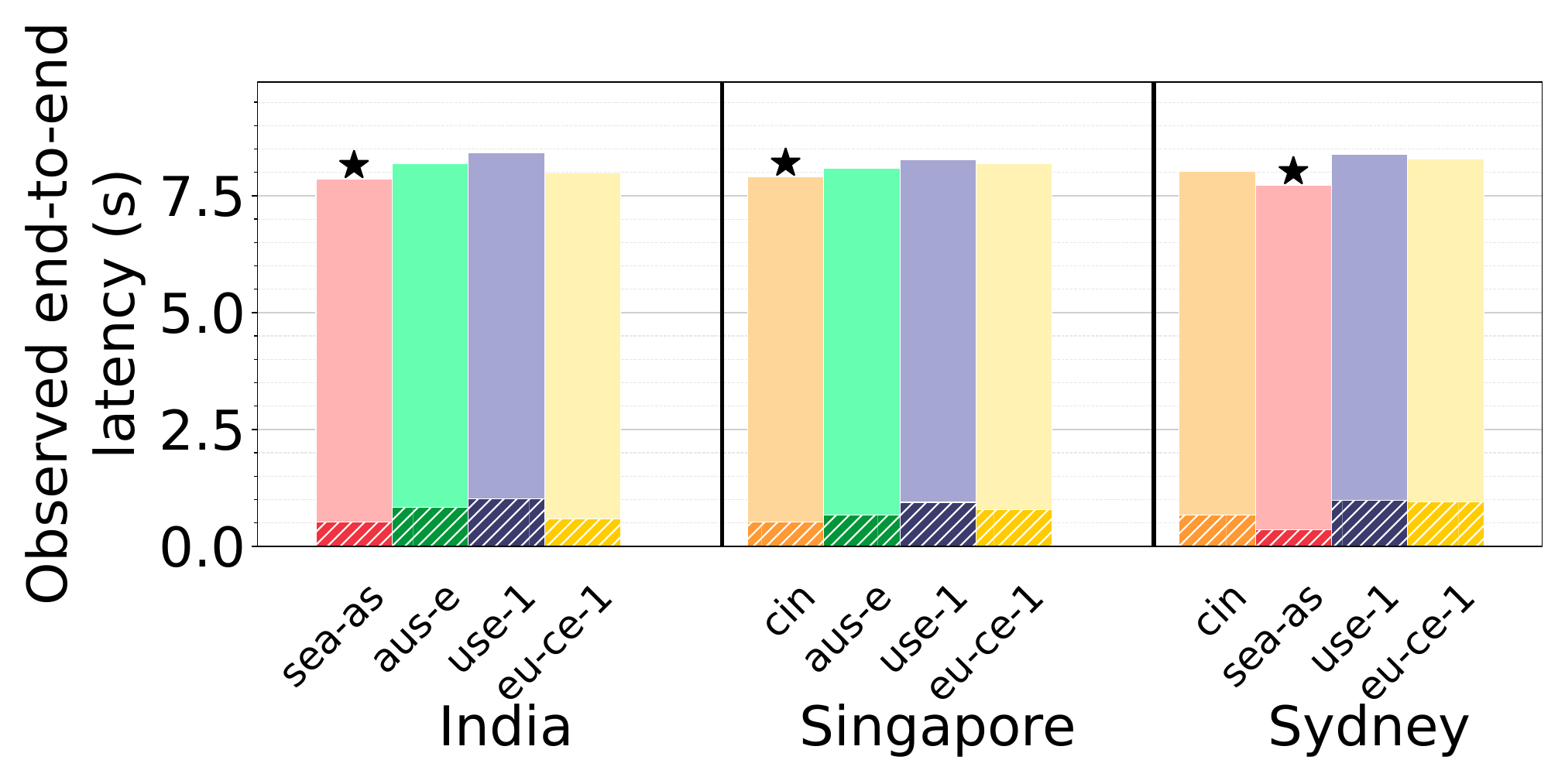}
     \label{fig:jpdc-mmc-image}
  }\\
  \subfloat[Math]{
    \includegraphics[width=0.7\columnwidth]{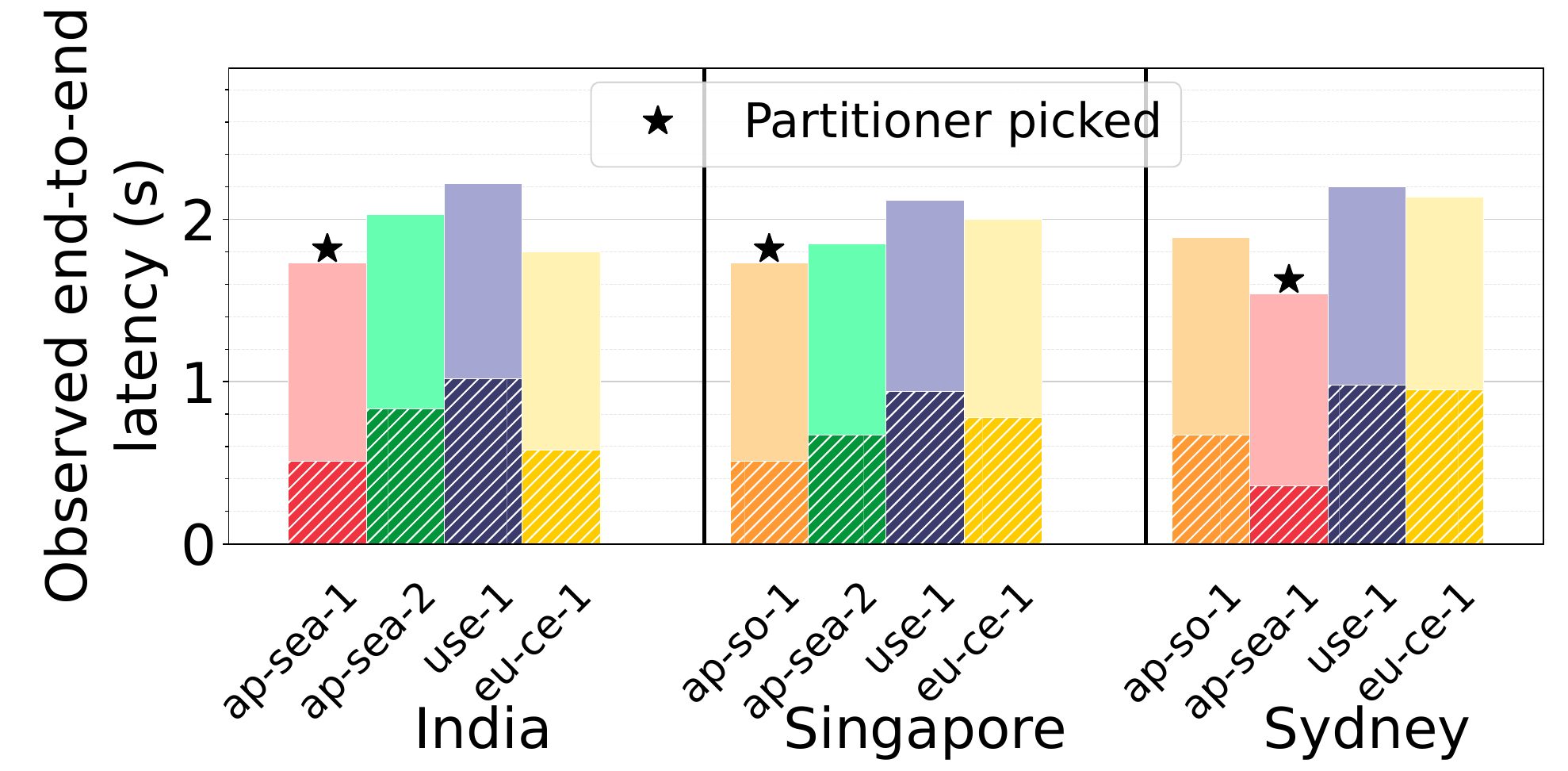}
     \label{fig:jpdc-mmc-math}
  }\\
  \subfloat[Text]{
    \includegraphics[width=0.7\columnwidth]{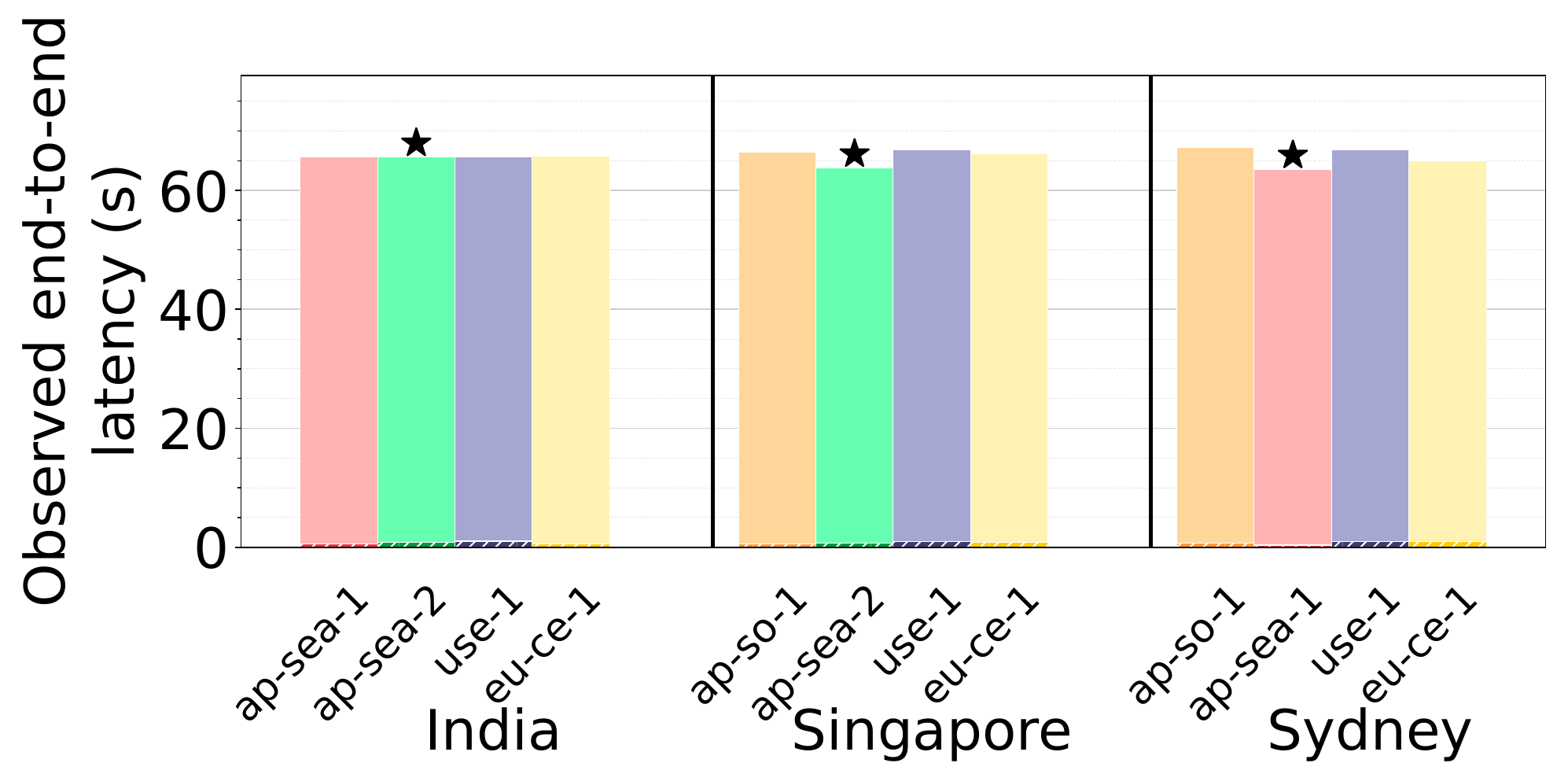}
     \label{fig:jpdc-mmc-text}
  }
  \caption{Observed end-to-end latency across the evaluated AWS and Azure targets in five geographic regions, decomposed into client-to-entry and workflow-execution latency. Markers identify targets selected by the placement model.}
 \label{fig:new-partitioning-multi-region-lat}
\end{figure}

\begin{figure}[t!]
\centering
\includegraphics[width=0.85\columnwidth]{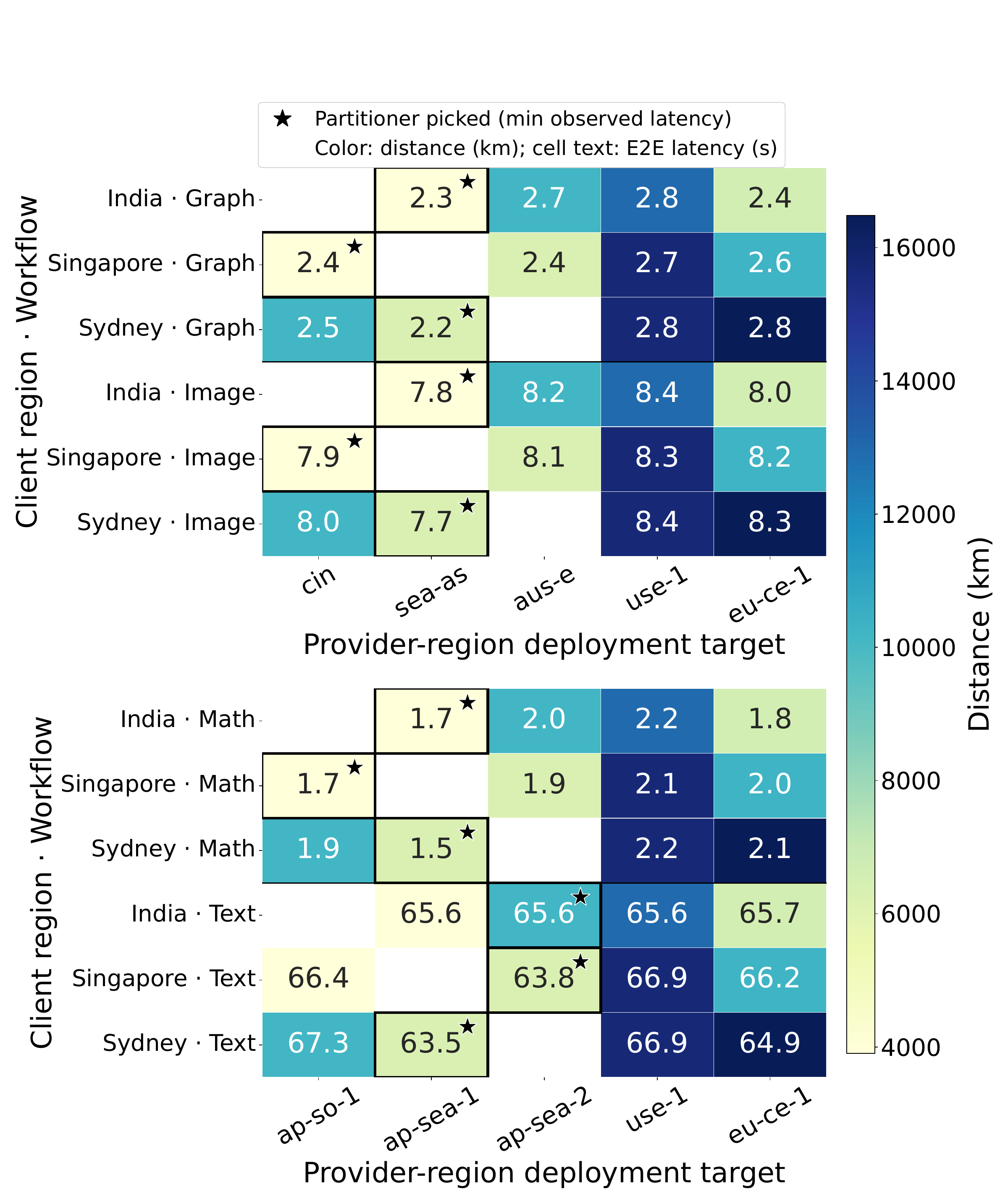}
\caption{Multi-region results for the Graph, Image, Math, and Text workflows across AWS and Azure targets. Cell values report observed end-to-end latency in seconds, color encodes client-to-target distance, and stars identify the target selected by the placement model.}
\label{fig:new-partitioning-multi-region}
\end{figure}

\begin{figure*}[t!]
\centering%
  \subfloat[Small Input Size BF wins]{
     \includegraphics[width=0.65\columnwidth]{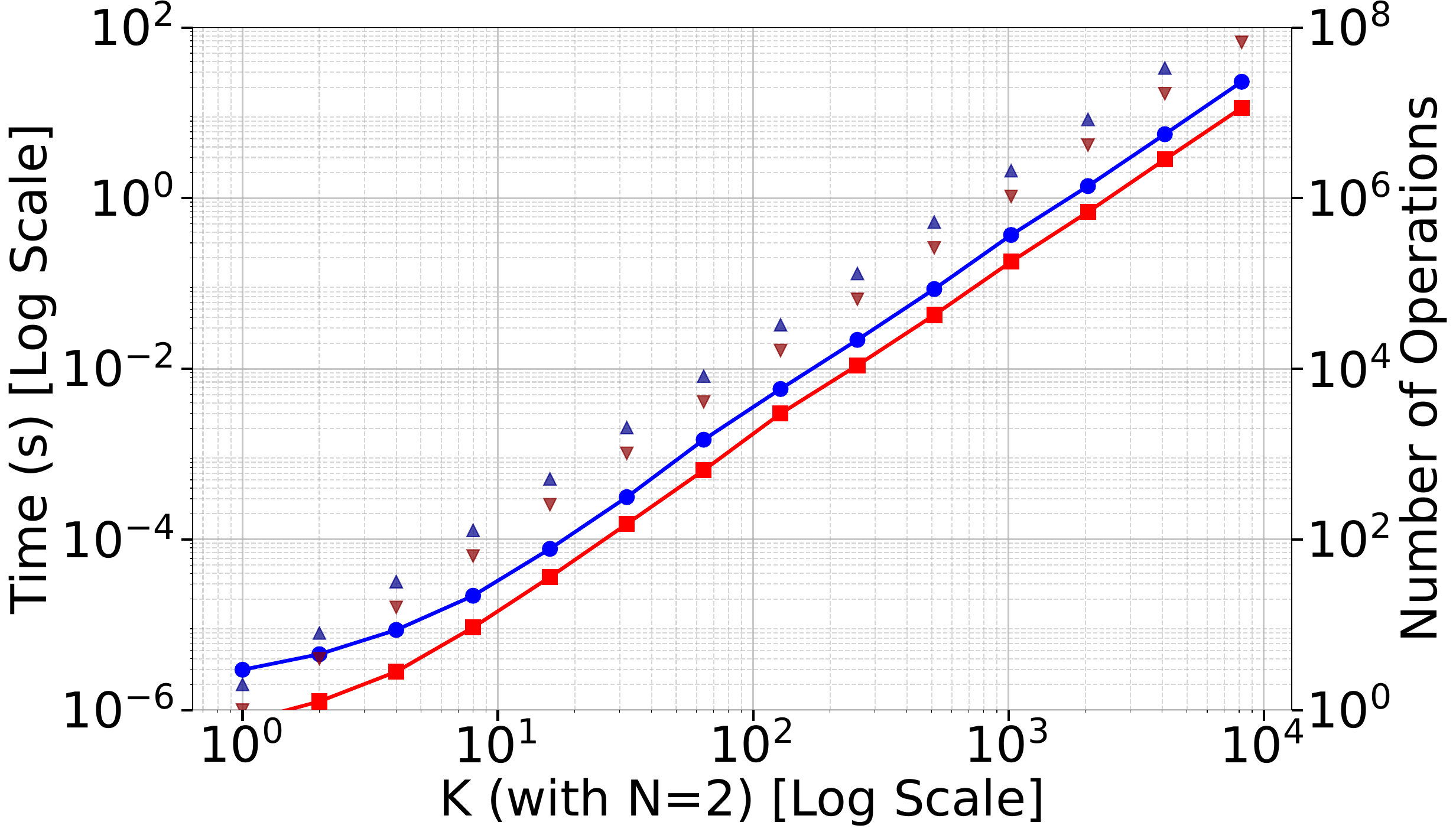}
     \label{fig:jpdc-bf-wins}
  }\\
  \subfloat[Varying K DP Wins]{
    \includegraphics[width=0.65\columnwidth]{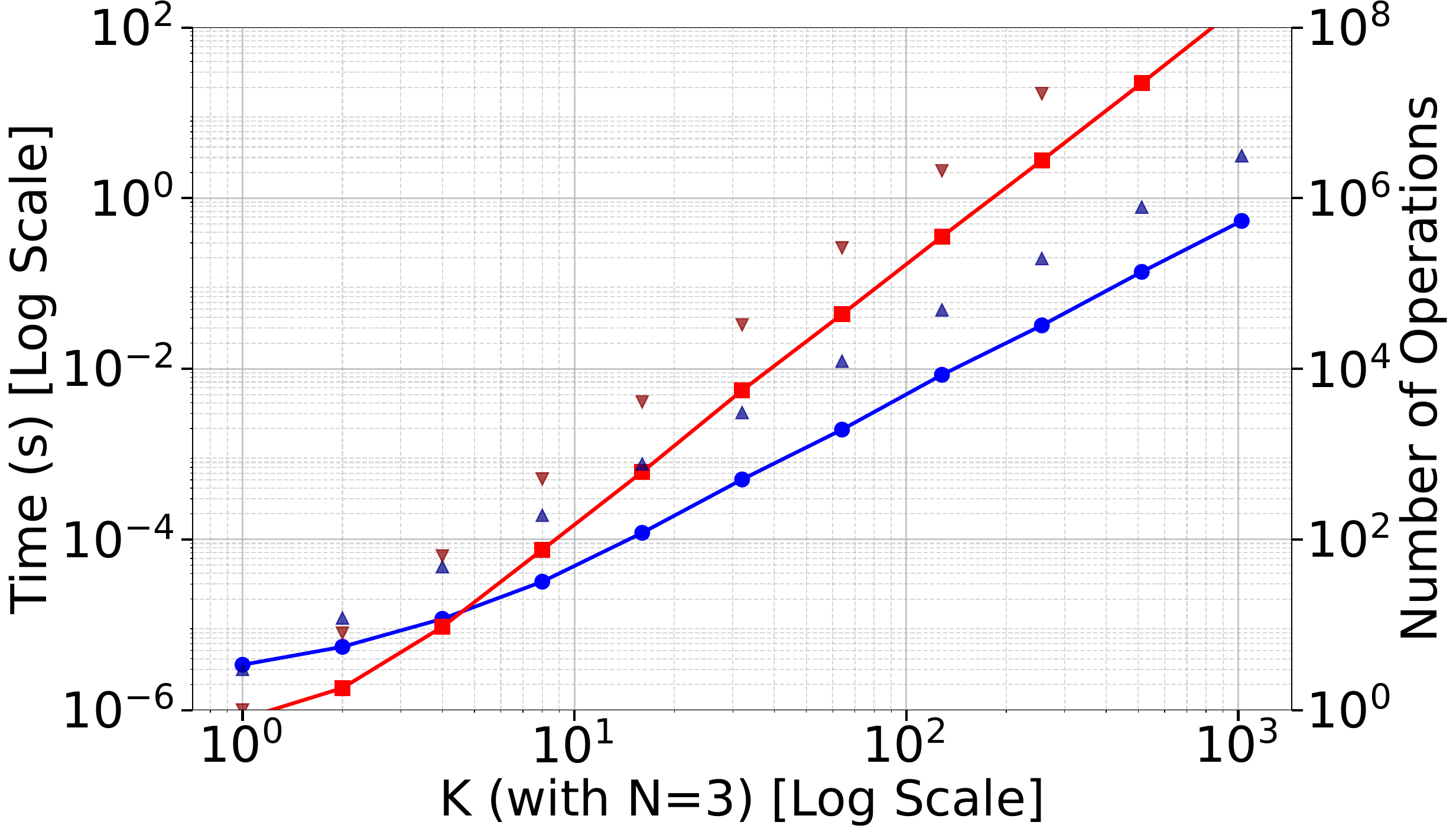}
     \label{fig:jpdc-dp-wins-1}
  }\\
  \subfloat[Varying N DP Wins]{
    \includegraphics[width=0.65\columnwidth]{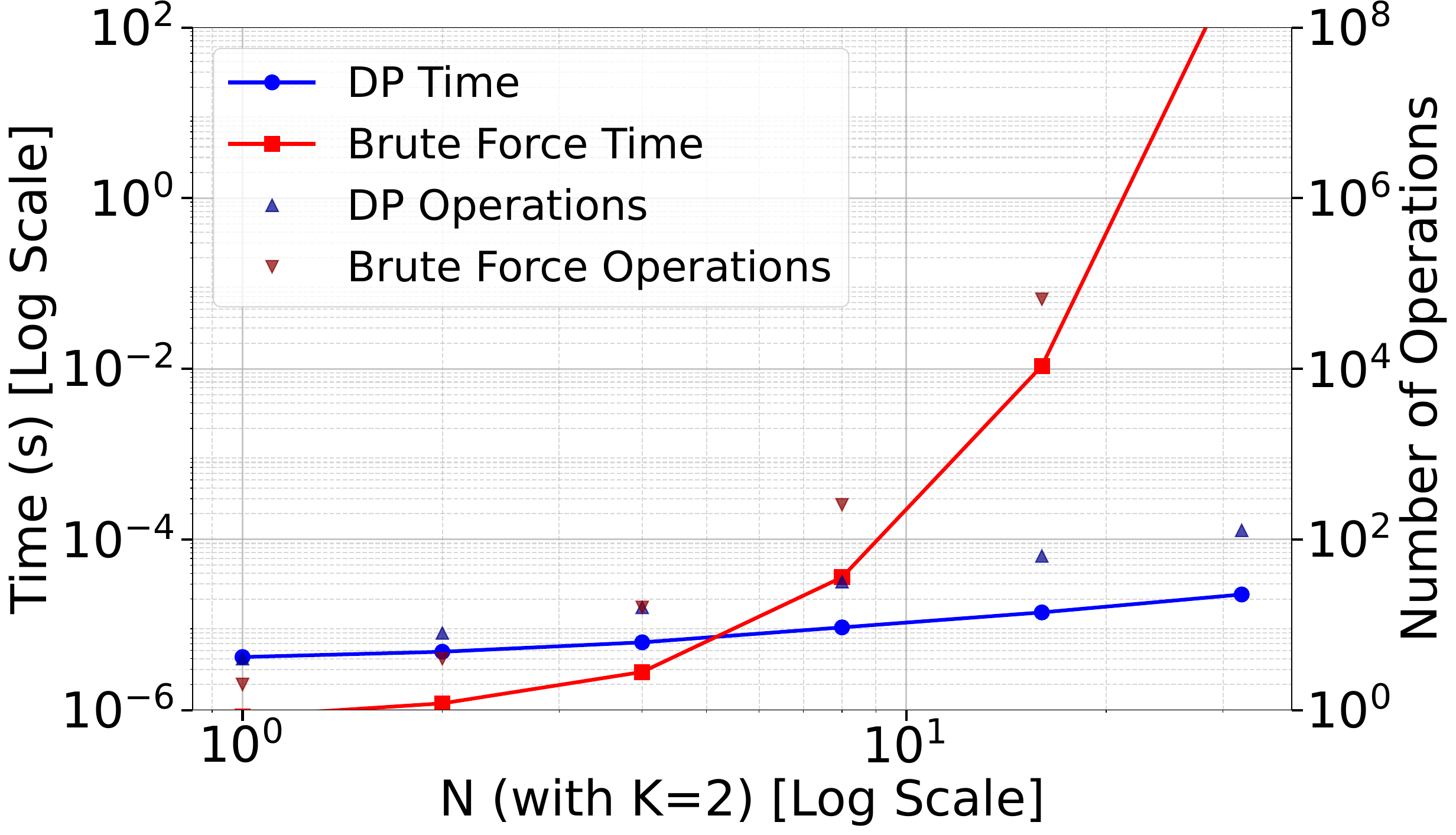}
     \label{fig:jpdc-dp-wins-2}
  }

\caption{Planner runtime and operation counts for placement DP and exhaustive enumeration as the numbers of workflow units $N$ and deployment targets $K$ vary.}
 \label{fig:dp-vs-brute}
\end{figure*}

\begin{figure}[t!]
\centering%
  \subfloat[Latency,Payload Varies]{
     \includegraphics[width=0.7\columnwidth]{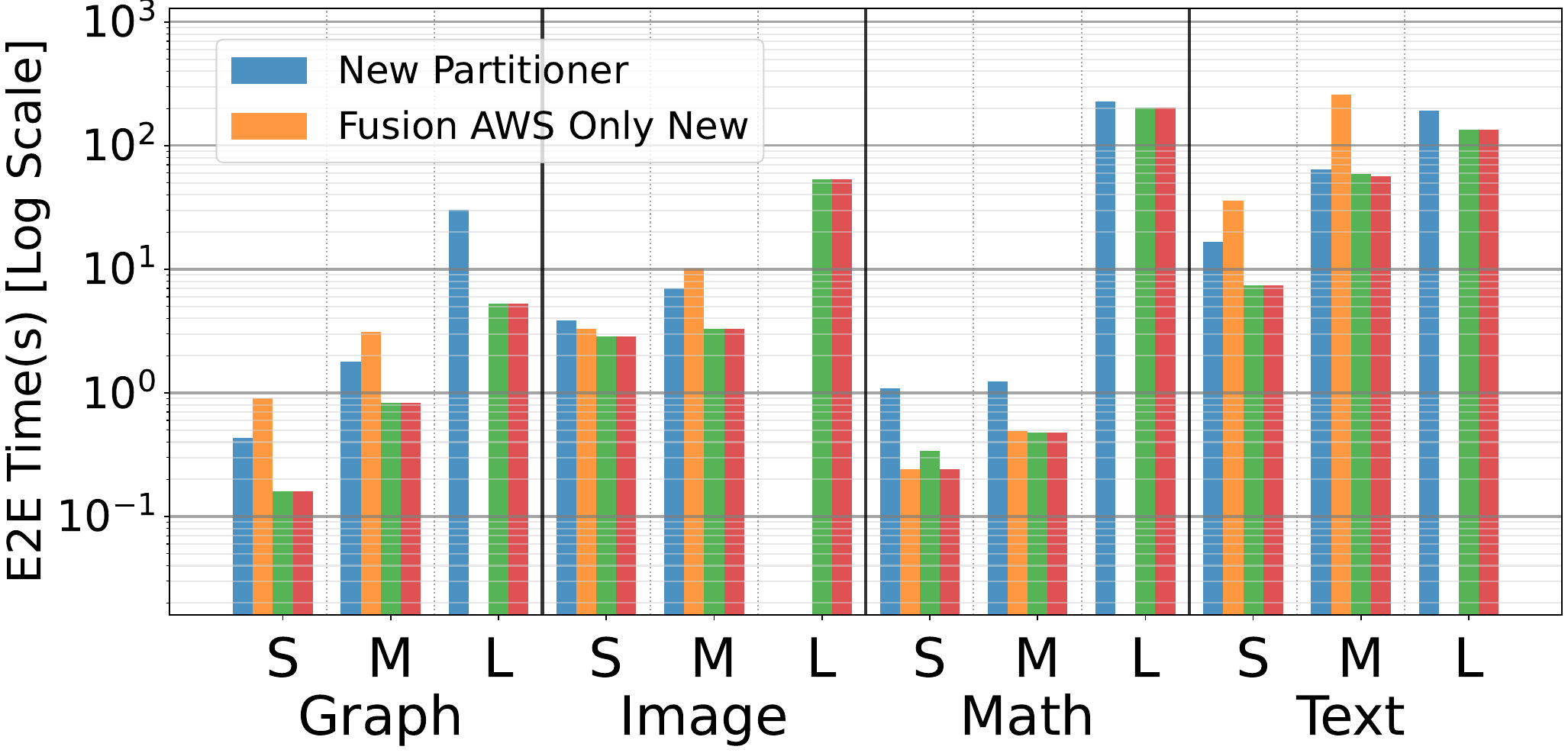}
     \label{fig:jpdc-fusion-payload}
  }\\
  \subfloat[Latency,RPS Varies]{
    \includegraphics[width=0.7\columnwidth]{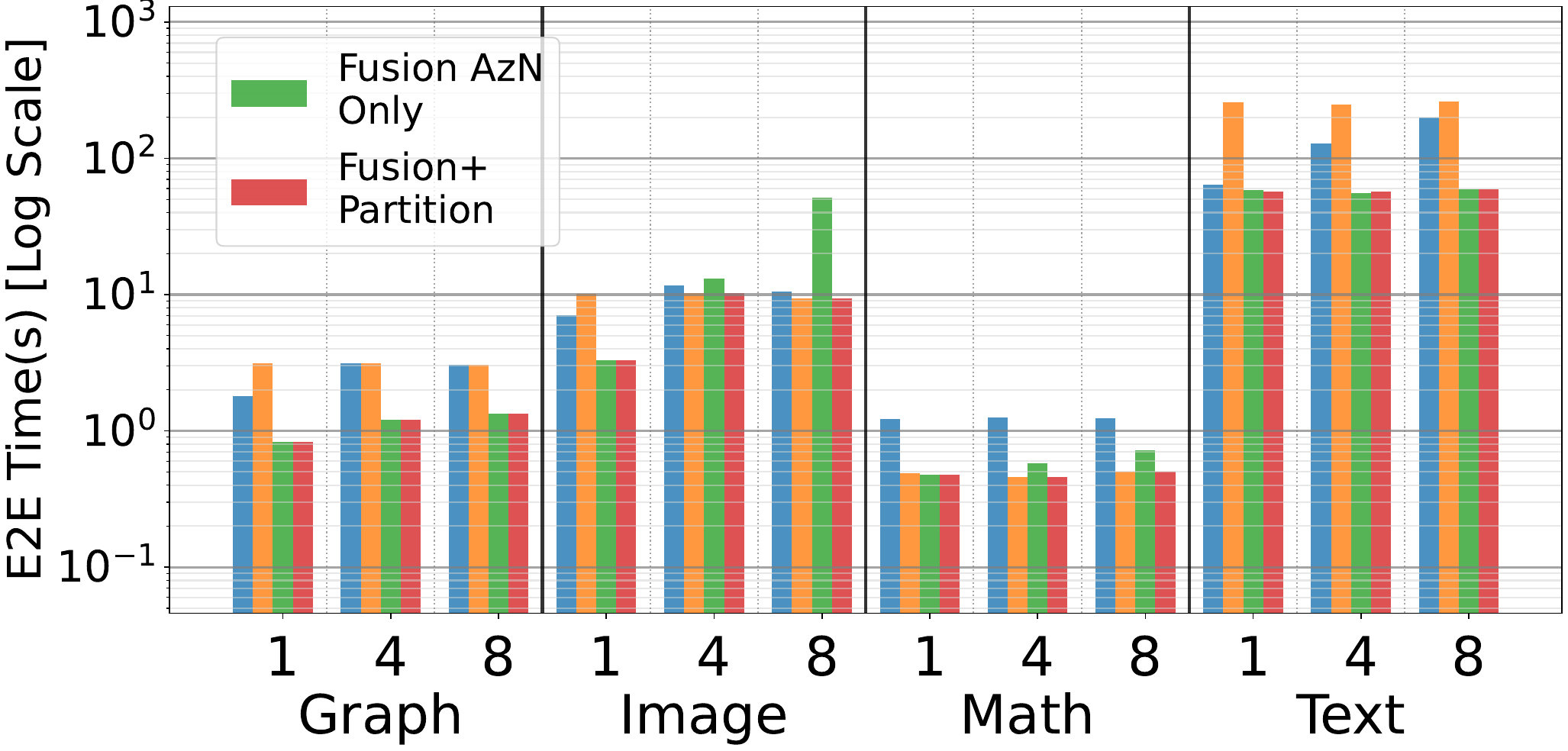}
     \label{fig:jpdc-fusion-rps}
  }\\
  \subfloat[Cost,Payload Varies]{
     \includegraphics[width=0.7\columnwidth]{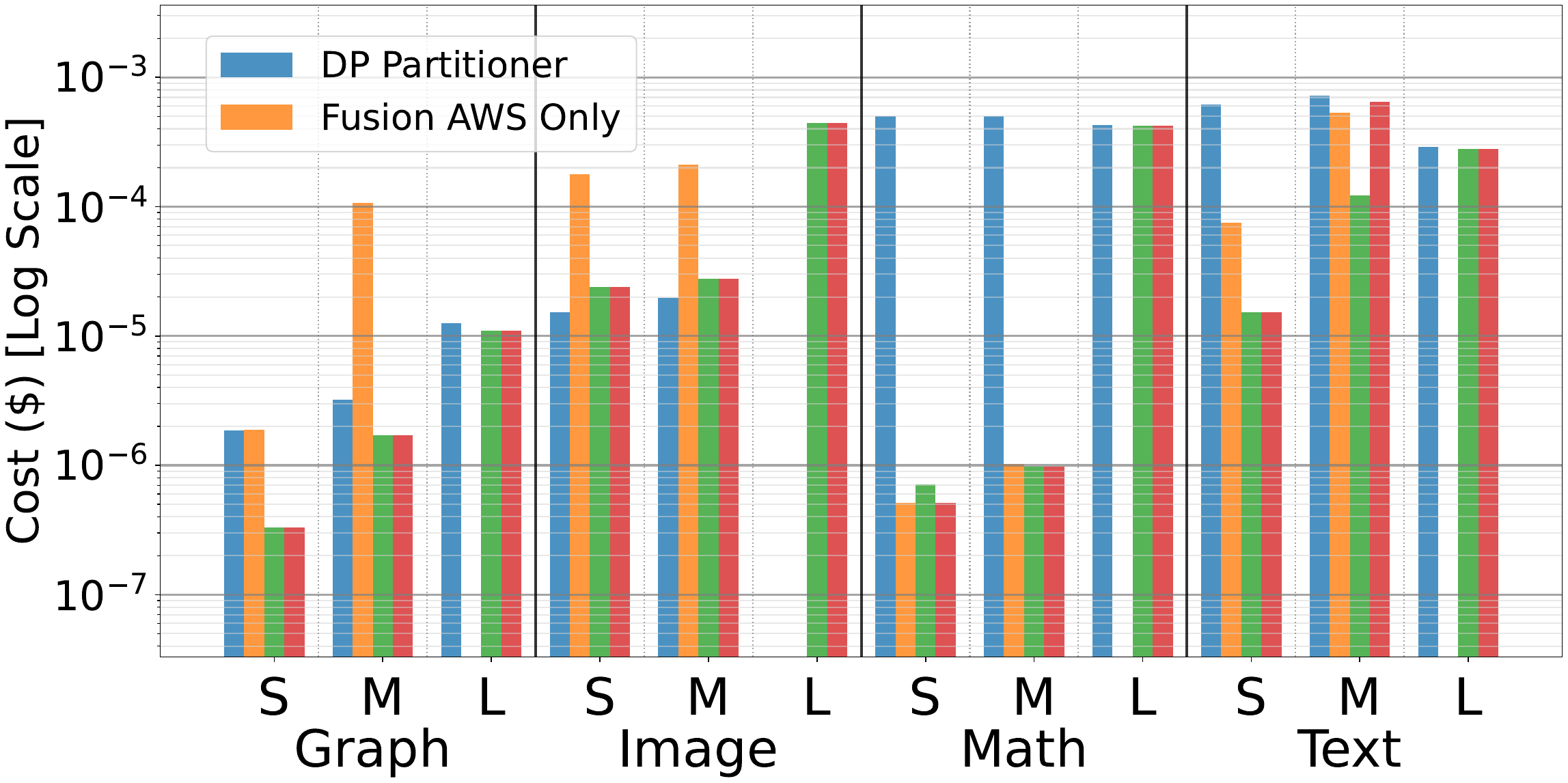}
     \label{fig:jpdc-fusion-payload-cost}
  }\\
  \subfloat[Cost,RPS Varies]{
    \includegraphics[width=0.7\columnwidth]{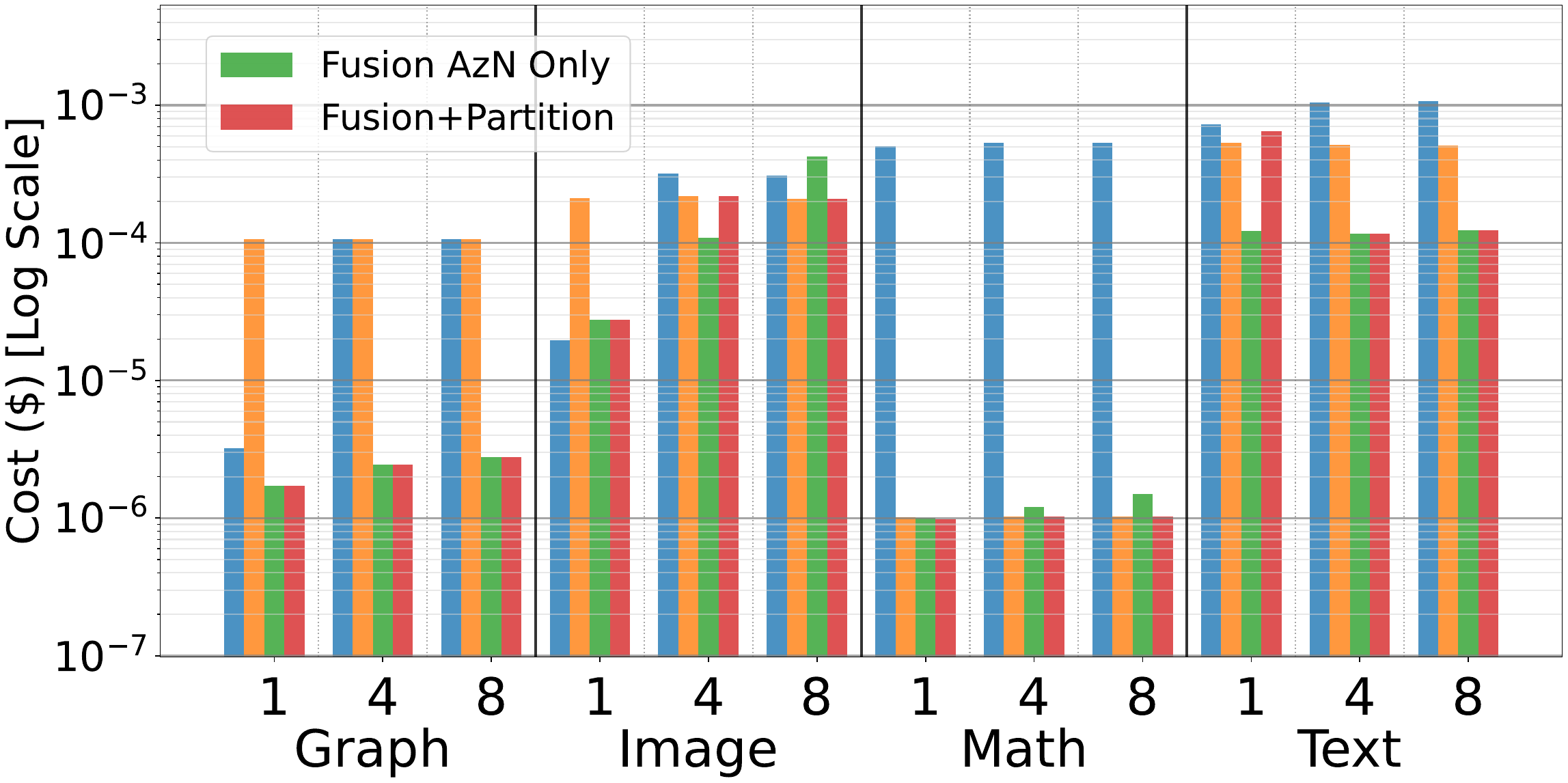}
     \label{fig:jpdc-fusion-rps-cost}
  }
  
\caption{Observed end-to-end latency and modeled per-invocation cost for placement-only, single-cloud fusion, and joint fusion--placement methods under varying payload size and request rate.}
 \label{fig:dp-with-fusion}
\end{figure}

\subsection{Placement across AWS and Azure} \label{sec:single-region-placement}

Fig.~\ref{fig:new-partitioning-single-region} compares the observed end-to-end latency of the single-cut planner and placement DP under varying payload size, request rate, and dynamic request traces.
The placement DP may generate multiple sub-DAGs and may return to a previously selected provider; it is not restricted to one cross-cloud boundary.

\takeaway{Cross-cloud placement helps when target-specific execution gains exceed the additional transfer overhead.} For the Image workflow with a medium payload, the DP selects an Azure--AWS--Azure placement with three sub-DAGs. Observed end-to-end latency falls from $10.2$~s for the best feasible single-cut placement (AWS--Azure) to $7.3$~s for the Azure--AWS--Azure placement with three sub-DAGs, a reduction of $28.4\%$.
The corresponding planner estimates are $9.5$~s and $6.1$~s, respectively, predicting the same ordering and a $35.8\%$ reduction (Fig.~\ref{fig:app-predicted-observed}). Thus, despite absolute prediction error, the model correctly favors the Azure--AWS--Azure plan for this case.
The placement executes the compute-intensive stages on Azure while using AWS for the intermediate segment, whose lower coordination overhead offsets the two cross-cloud transfers (Fig.~\ref{fig:jpdc-mmc-payload}).

\takeaway{The preferred placement depends on workflow structure and payload size.} For small payloads, the additional cross-cloud transfer is modest, and the DP can exploit target-specific differences in function execution and workflow coordination. Consistent with the underlying platform profiles~\cite{kulkarni2025faaschar}, communication-intensive and high-fan-out stages generally favor AWS, while several compute-intensive stages execute faster on Azure. As the payload grows, cross-target transfer becomes more expensive and provider payload constraints remove otherwise valid placements. Consequently, the DP selects cross-cloud execution only when its estimated execution-time benefit exceeds these overheads (Fig.~\ref{fig:jpdc-mmc-payload}).

\takeaway{Higher request rates reduce the benefit of heterogeneous placement for most workflows.} At 4 and 8 requests/s, the Graph, Math, and Image workflows increasingly favor AWS because its observed coordination latency grows more slowly under the evaluated workloads. The Text workflow remains a counter-example: its compute-intensive \texttt{Encrypt} stage can remain on Azure even when the surrounding fan-out stages execute on AWS. The dynamic Sawtooth, Step, and Alibaba traces show the same general behavior, although the selected placement depends on the instantaneous and aggregate load represented by each trace (Figs.~\ref{fig:jpdc-mmc-rps} and \ref{fig:jpdc-mmc-dynamism}).

The DP is exact for the profiled latency model. Fig.~\ref{fig:new-partitioning-single-region} reports the observed latency of the plans enacted by the two planners, while Fig.~\ref{fig:app-predicted-observed} reports the deviation between predicted and observed latencies.

Overall, RQ1 shows that no deployment target is uniformly preferable. The DP is useful when a workflow contains stages with complementary provider preferences, while single-cloud execution remains preferable when transfer or load-dependent orchestration overhead dominates.

\subsection{Placement across Multiple Regions} \label{sec:multi-region-placement}
We evaluate client and workflow location using three client regions and AWS and Azure targets in five geographic regions. Fig.~\ref{fig:new-partitioning-multi-region-lat} decomposes client-to-entry and workflow-execution latency, while Fig.~\ref{fig:new-partitioning-multi-region} summarizes the lowest-latency target for each client--workflow pair.

\takeaway{The DP selects one regional target when inter-region transfer dominates the benefit of partitioning.} 
The planner does not partition any evaluated workflow across regions because every modeled cross-region split has higher estimated latency than the selected single-target plan. Fig.~\ref{fig:new-partitioning-multi-region-lat} reports the observed latency of these selected regional targets.
Instead, the planner selects one provider-region target for each client and workflow; Figs.~\ref{fig:new-partitioning-multi-region-lat} and~\ref{fig:new-partitioning-multi-region} report the corresponding observed single-target latencies. This is a useful negative result: although the algorithm permits multiple segments and targets, it avoids distribution when the additional network latency exceeds the potential reduction in function execution or intra-platform coordination time.

\takeaway{Regional selection follows measured end-to-end latency rather than geographic distance alone.} The selected target is not always located in the same named region as the client. Differences in provider routing, client-to-entry latency, and workflow execution time can cause a nearby alternative region to have lower end-to-end latency. For example, the lowest observed end-to-end latency occurs at Singapore targets for some India- and Sydney-originating requests and at India targets for some Singapore-originating requests (Fig.~\ref{fig:new-partitioning-multi-region}). Accordingly, the regional model uses measured directional latency rather than physical distance alone as its placement input.

These results answer RQ2: regional diversity broadens the candidate set, but does not imply that a workflow should span regions. For the evaluated workflows, measured client-to-target and inter-region latencies favor one regional deployment target.

\subsection{Impact of Joint Fusion and Placement} \label{sec:joint-evaluation}

We evaluate the joint fusion--placement DP using four methods: placement-only DP, fusion with all functions placed on AWS, fusion with all functions placed on Azure, and joint fusion and placement. The comparison covers three payload sizes at 1 request/s and two higher request rates using the medium payload. Fig.~\ref{fig:dp-with-fusion} reports the observed end-to-end latency and modeled per-invocation cost.

\takeaway{Joint fusion and placement reduce latency by eliminating workflow transitions while retaining beneficial cross-cloud placements.} Across paired configurations with observed results for both methods, the joint DP reduces end-to-end latency by a mean of $\approx55\%$ relative to placement-only DP.
The largest improvements occur when workflow coordination contributes a substantial fraction of the end-to-end latency. For example, fusion eliminates intermediate workflow-engine transitions within a segment, while placement retains the option to execute other segments on a target where their functions run faster (Figs.~\ref{fig:jpdc-fusion-payload} and \ref{fig:jpdc-fusion-rps}).

The improvement depends on the workflow and workload. The Math workflow shows consistent latency reductions across the evaluated payload sizes and request rates, while the Image workflow has smaller latency gains at higher request rates. The Text workflow benefits at higher rates because the planner can retain its compute-intensive stages on Azure while reducing coordination overhead elsewhere. These results show that optimizing fusion and placement jointly can outperform either single-cloud fusion or placement alone.

\takeaway{Fusion is most useful when coordination overhead exceeds the cost of lost function boundaries.} Fusing consecutive functions removes serialization, state transitions, and intermediate data transfers. However, it is not uniformly beneficial. A fusion may increase latency if it serializes functions that would otherwise execute concurrently, and may increase cost if a high-memory function raises the billing tier for the entire fused interval. The joint DP considers only admissible intervals along the supported linear spine, thereby retaining parallel execution within the task-parallel units that it does not fuse.

\takeaway{Joint optimization reduces modeled cost for most evaluated configurations, but memory heterogeneity can make fusion unfavorable.} Across the measured fusion configurations, the joint DP reduces modeled per-invocation cost by a mean of $\approx48\%$ relative to placement-only DP. 
The reduction primarily results from eliminating separately billed function executions, workflow transitions, and intermediate data operations (Figs.~\ref{fig:jpdc-fusion-payload-cost} and \ref{fig:jpdc-fusion-rps-cost}). In contrast, the planner may avoid fusion when the maximum memory requirement of the fused functions would apply to a substantially longer execution interval.

The Math workflow with a small payload exhibits the largest modeled cost reduction, 99.9\%. 
The modeled cost decreases from  $\approx \$5.0\times10^{-4}$ per invocation under placement-only DP to $\$5.1\times10^{-7}$ with joint fusion and placement because fusion eliminates most separately billed workflow-state transitions.
This is an extreme case rather than a representative aggregate result; the mean reduction across the measured fusion configurations is 48\%.

These results answer RQ3: joint optimization provides the largest benefit when a workflow contains removable orchestration boundaries and target-specific execution preferences. Its benefit is smaller when task parallelism, memory-tier inflation, or transfer overhead dominates.

\subsection{Planner Correctness and Scalability} \label{sec:planner-scalability} \label{sec:dp-perf}

We compare the runtime and operation count of the placement DP with exhaustive enumeration using the same latency inputs. The exhaustive method evaluates all $K^N$ assignments of $N$ workflow units to $K$ deployment targets, while the placement DP runs in $\mathcal{O}(NK^2)$ time. Both methods execute on the same machine with 32 AMD Opteron cores and 8~GB of memory. When $N$ or $K$ exceeds the dimensions of the measured workflows, we cyclically replicate their measured profile vectors to construct synthetic planner stress tests.

Across the placement-DP comparisons with exhaustive enumeration (Figs.~\ref{fig:jpdc-bf-wins}--\ref{fig:jpdc-dp-wins-2}), the median DP runtime is $1.20\times10^{-4}$~s and the maximum is $23.2$~s at $K=8192$ and $N=2$.
In the additional DP-only scaling experiments (appendix,~\ref{fig:jpdc-dp-scaling-1} and ~\ref{fig:jpdc-dp-scaling-2}), the median is $8.89$~s and the maximum is $94.3$~s(at K=1024, N=512).

\takeaway{The placement DP returns the same minimum-latency plan as exhaustive enumeration.} For every configuration in which exhaustive enumeration completes, both methods return the same objective value and placement. This provides an empirical check of Algorithm~\ref{alg:dp-placement} against an exact oracle for tractable problem sizes.

\takeaway{Dynamic programming becomes advantageous as the number of workflow units grows.} For $N=2$, both exhaustive enumeration and the DP perform work that is approximately quadratic in $K$, and exhaustive enumeration can be faster at small sizes because it has lower state-management overhead (Fig.~\ref{fig:jpdc-bf-wins}). This case does not demonstrate an asymptotic advantage for the DP. In contrast, for $N=3$ and increasing $K$, exhaustive enumeration grows as $K^3$, while the DP remains quadratic in $K$. At $K=1024$, the DP completes in 0.54~s compared to 186.7~s for exhaustive enumeration, a speedup of approximately $345\times$ (Fig.~\ref{fig:jpdc-dp-wins-1}).

\takeaway{The planning-time gap grows rapidly with workflow length.} With $K=2$, exhaustive enumeration grows exponentially with $N$, while the DP grows linearly in $N$. At $N=32$, the DP completes in $2.27\times10^{-5}$~s, compared to 741~s for exhaustive enumeration (Fig.~\ref{fig:jpdc-dp-wins-2}). 
The additional DP-only stress tests (Fig.~\ref{fig:dp-vs-brute-appendix} in Appendix) confirm approximately linear growth with $N$ for fixed $K$ and quadratic growth with $K$ for fixed $N$. Even with $K=1024$ targets and $N=4$ units, the placement DP completes in approximately $0.78$~s. The larger runtimes occur only for synthetic inputs with hundreds of units or thousands of targets.
The implementation caps $T$ at 1,000, bounding the budget-state dimension for the evaluated workflows.

These results answer RQ4: the placement DP is exact for the modeled ordered-unit problem, remains practical for the intended deployment sizes, and scales to synthetic inputs for which exhaustive enumeration becomes infeasible. The synthetic large-$N$ and large-$K$ experiments evaluate planner complexity rather than representing deployments with thousands of actual cloud targets.

\subsection{Summary of Findings} \label{sec:experimental-summary}

The evaluation yields four principal findings. First, cross-cloud placement reduces latency when target-specific execution or coordination gains exceed the cost of transferring intermediate data. Second, the measured inter-region overhead causes the planner to select one regional target for the evaluated workflows rather than partition them across regions. Third, joint fusion and placement reduce both latency and modeled cost on average, but fusion may be unattractive when it removes useful parallelism or raises the memory tier of a long fused interval. Finally, the placement DP matches exhaustive enumeration for tractable inputs and scales polynomially with workflow units and deployment targets. These findings are specific to the evaluated workflows, provider configurations, and measured profiles; changes to cloud runtimes, prices, or network conditions may alter the selected plans.

\subsection{Limitations and Threats to Validity} \label{sec:limitations}

The results depend on the evaluated AWS and Azure regions, runtime configurations, and experiment periods; changes to provider software, background load, network routing, or pricing may alter the selected plans. The optimizer uses profiled latencies and modeled per-invocation costs rather than aggregate provider bills. Further, fusion latency is estimated as the sum of constituent function latencies, while fused memory is their maximum; shared initialization, memory-dependent CPU allocation, cold starts, and dependency interference may cause observed behavior to differ from these estimates. The implementation currently supports Python functions and admissible partition and fusion points along a linear workflow spine, so the results do not establish effectiveness for arbitrary DAG partitioning. We mitigate cloud variability by submitting $300$--$2645$ workflow invocations per configuration. The error-bars in plots show $Q_1$--$Q_3$ of completed invocation latencies, and we report the median observed end-to-end latency for the selected plans.

\section{Conclusion}
\label{sec:conclude}
In this paper, we presented \XF, a system for compiling and optimizing FaaS workflows across public clouds. \XF generates provider-native AWS and Azure sub-workflows and the connectors required for cross-cloud execution. We developed an $\mathcal{O}(NK^2)$ dynamic program for placing ordered workflow units across deployment targets, and a separate $\mathcal{O}(N^2K^2T)$ algorithm that jointly selects function fusions and placements under a cost budget.
Joint fusion and placement reduce end-to-end latency by a mean of $\approx55\%$ and modeled per-invocation cost by a mean of $\approx48\%$ relative to the placement-only DP baseline across the measured fusion configurations.

The \XF abstractions have since enabled QXFaaS hybrid quantum--classical workflows~\cite{ccgrid-quantum} and XFAGENT multi-cloud agentic workflows with iterative control flow and FaaS-hosted MCP services~\cite{agentfaas-ipdpsw,xfagent}. The current optimizer supports Python workflows along an admissible linear spine; future work will consider richer control flow, failure semantics, and online adaptation to cloud performance and pricing.

\section*{Acknowledgments}
This work was supported by the IBM-IISc Hybrid Cloud Lab (IIHCL).
The authors thank students from the DREAM:Lab, IISc for their assistance with experiments.

The authors used AI-assisted tools only for language refinement and clarity. All ideas, methods, experiments, results and conclusions are the authors' own, and the final manuscript was reviewed and approved by the authors.

\bibliographystyle{plain}
\bibliography{arxiv}

@inproceedings{ristov2022godeploy,
  title={GoDeploy: Portable Deployment of Serverless Functions in Federated FaaS},
  author={Ristov, Sashko and Brandacher, Simon and Felderer, Michael and Breu, Ruth},
  booktitle={IEEE Cloud Summit},
  pages={38--43},
  year={2022}
}

@article{faaslight,
author = {Liu, Xuanzhe and Wen, Jinfeng and Chen, Zhenpeng and Li, Ding and Chen, Junkai and Liu, Yi and Wang, Haoyu and Jin, Xin},
title = {FaaSLight: General Application-Level Cold-Start Latency Optimization for Function-as-a-Service in Serverless Computing},
year = {2023},
journal = {ACM Transactions on Software Engineering and Methodology},
}

@inproceedings{faascache,
author = {Fuerst, Alexander and Sharma, Prateek},
title = {FaasCache: Keeping Serverless Computing Alive with Greedy-Dual Caching},
year = {2021},
booktitle = {ACM International Conference on Architectural Support for Programming Languages and Operating Systems (ASPLOS)},
pages = {386–400}}

@inproceedings{works2016,
author={Maciej Malawski},
title={Towards Serverless Execution of Scientific Workflows -- HyperFlow Case Study},
booktitle={Workflows in Support of Large-Scale Science (WORKS) Workshop},
year={2016}
}

@article{wisefuse2022,
author = {Mahgoub, Ashraf and Yi, Edgardo Barsallo and Shankar, Karthick and Minocha, Eshaan and Elnikety, Sameh and Bagchi, Saurabh and Chaterji, Somali},
title = {WISEFUSE: Workload Characterization and DAG Transformation for Serverless Workflows},
year = {2022},
volume = {6},
number = {2},
journal = {ACM Measurement and Analysis of Computing Systems},
pages={1--28},
}

@inproceedings{maissen2020faasdom,
  title={Faasdom: A benchmark suite for serverless computing},
  author={Maissen, Pascal and Felber, Pascal and Kropf, Peter and Schiavoni, Valerio},
  booktitle={ACM International Conference on Distributed and Event-based Systems (DEBS)},
  OPTpages={73--84},
  year={2020}
}

@INPROCEEDINGS{ccgrid-quantum,
  author={Jha, Vaibhav and Srivastava, Shikhar and Pal, Tarun Harishchandra and Kavitha, Vaishnav Manoj and Majumdar, Ritajit and Khare, Tuhin and Seshadri, Padmanabha Venkatagiri and Kulkarni, Varad and Ray, Anupama and Simmhan, Yogesh},
  booktitle={2025 IEEE 25th International Symposium on Cluster, Cloud and Internet Computing (CCGrid)}, 
  title={Choreography and Profiling of Quantum-Classical FaaS Workflows on Hybrid Clouds}, 
  year={2025},
  volume={},
  number={},
  pages={01-11},
  doi={10.1109/CCGRID64434.2025.00069}}

@article{mahmoudi2020performance,
  title={Performance modeling of serverless computing platforms},
  author={Mahmoudi, Nima and Khazaei, Hamzeh},
  journal={IEEE Transactions on Cloud Computing},
  volume={10},
  number={4},
  pages={2834--2847},
  year={2020},
  publisher={IEEE}
}

@article{burckhardt2021durable,
  title={Durable functions: semantics for stateful serverless},
  author={Burckhardt, Sebastian and Gillum, Chris and Justo, David and Kallas, Konstantinos and McMahon, Connor and Meiklejohn, Christopher S},
  journal={ACM Programming Languages},
  volume={5},
  number={OOPSLA},
  pages={1--27},
  year={2021}
}

@inproceedings{kotni2021faastlane,
  title={Faastlane: Accelerating {Function-as-a-Service} Workflows},
  author={Kotni, Swaroop and Nayak, Ajay and Ganapathy, Vinod and Basu, Arkaprava},
  booktitle={USENIX Annual Technical Conference (ATC)},
  pages={805--820},
  year={2021}
}

@inproceedings{jiang2017serverless,
  title={Serverless execution of scientific workflows},
  author={Jiang, Qingye and Lee, Young Choon and Zomaya, Albert Y},
  booktitle={International Conference on Service-Oriented Computing (ICSOC)},
  pages={706--721},
  year={2017}
}

@inproceedings{mahgoub2021sonic,
  title={$\{$SONIC$\}$: Application-aware Data Passing for Chained Serverless Applications},
  author={Mahgoub, Ashraf and Wang, Li and Shankar, Karthick and Zhang, Yiming and Tian, Huangshi and Mitra, Subrata and Peng, Yuxing and Wang, Hongqi and Klimovic, Ana and Yang, Haoran and others},
  booktitle={USENIX Annual Technical Conference (ATC)},
  pages={285--301},
  year={2021}
}

@article{malawski2020serverless,
  title={Serverless Execution of Scientific Workflows: Experiments with HyperFlow, AWS Lambda and Google Cloud Functions},
  author={Malawski, Maciej and Gajek, Adam and Zima, Adam and Balis, Bartosz and Figiela, Kamil},
  journal={Future Generation Computer Systems},
  volume={110},
  pages={502--514},
  year={2020}
}

@inproceedings{ustiugov2021benchmarking,
  title={Benchmarking, analysis, and optimization of serverless function snapshots},
  author={Ustiugov, Dmitrii and Petrov, Plamen and Kogias, Marios and Bugnion, Edouard and Grot, Boris},
  booktitle={ACM International Conference on Architectural Support for Programming Languages and Operating Systems (ASPLOS)},
  pages={559--572},
  year={2021}
}

@article{castro2019rise,
  title={The rise of serverless computing},
  author={Castro, Paul and Ishakian, Vatche and Muthusamy, Vinod and Slominski, Aleksander},
  journal={Communications of the ACM},
  volume={62},
  number={12},
  pages={44--54},
  year={2019}
}

@inproceedings{roy2022mashup,
  title={Mashup: making serverless computing useful for HPC workflows via hybrid execution},
  author={Roy, Rohan Basu and Patel, Tirthak and Gadepally, Vijay and Tiwari, Devesh},
  booktitle={ACM SIGPLAN Symposium on Principles and Practice of Parallel Programming (PPoPP)},
  pages={46--60},
  year={2022}
}

@inproceedings{majewski2021algorithms,
  title={Algorithms for scheduling scientific workflows on serverless architecture},
  author={Majewski, Marcin and Pawlik, Maciej and Malawski, Maciej},
  booktitle={IEEE/ACM International Symposium on Cluster, Cloud and Internet Computing (CCGRID)},
  pages={782--789},
  year={2021}
}

@inproceedings{chard2020funcx,
  title={Funcx: A federated function serving fabric for science},
  author={Chard, Ryan and Babuji, Yadu and Li, Zhuozhao and Skluzacek, Tyler and Woodard, Anna and Blaiszik, Ben and Foster, Ian and Chard, Kyle},
  booktitle={International symposium on high-performance parallel and distributed computing (HPDC)},
  pages={65--76},
  year={2020}
}

@inproceedings{mahgoub2022orion,
  title={$\{$ORION$\}$ and the three rights: Sizing, bundling, and prewarming for serverless $\{$DAGs$\}$},
  author={Mahgoub, Ashraf and Yi, Edgardo Barsallo and Shankar, Karthick and Elnikety, Sameh and Chaterji, Somali and Bagchi, Saurabh},
  booktitle={USENIX Symposium on Operating Systems Design and Implementation (OSDI)},
  pages={303--320},
  year={2022}
}

@techreport{fox:wosc:2017,
  author = {Fox, Geoffrey Charles and {Vatche Ishakian} and Muthusamy, Vinod and Slominski, Aleksander},
  title = {Status of Serverless Computing and Function-as-a-Service (FaaS) in Industry and Research},
  institution = {International Workshop on Serverless Computing (WoSC)},
  year = {2017}
}

@misc{serverless:cncf:2018,
  author      = {CNCF},
  title       = {Serverless Workflow},
  year        = {2023},
note={https://serverlessworkflow.github.io/}
}

@inproceedings{daw2020xanadu,
  title={Xanadu: Mitigating cascading cold starts in serverless function chain deployments},
  author={Daw, Nilanjan and Bellur, Umesh and Kulkarni, Purushottam},
  booktitle={ACM/IFIP International Middleware Conference},
  pages={356--370},
  year={2020}
}

@misc{aws-lambda,
  author      = {AWS},
  title       = {AWS Lambda},
  year        = {2023},
note={https://aws.amazon.com/lambda/}
}

@misc{azure-functions,
  author      = {Microsoft Azure},
  title       = {Azure Functions},
  year        = {2023},
note={https://azure.microsoft.com/en-in/products/functions/}
}

@misc{synapse,
  author      = {{CNCF}},
  title       = {Synapse},
  year        = {2023},
note={https://github.com/serverlessworkflow/synapse}
}

@misc{argo,
  author      = {Argo},
  title       = {Argo Workflows - The workflow engine for Kubernetes},
  year        = {2023},
note={https://argoproj.github.io/argo-workflows/}
}

@misc{knative,
  author      = {Knative},
  title       = {Serverless Containers in Kubernetes environments},
  year        = {2023},
note={https://knative.dev/docs/}
}

@misc{eventmesh,
  author      = {Eventmesh},
  title       = {Apache EventMesh},
  year        = {2023},
note={https://eventmesh.apache.org/}
}

@misc{kogito,
  author      = {Kogito},
  title       = {Kogito Serverless Workflow Guides},
  year        = {2023},
note={https://kiegroup.github.io/kogito-docs/serverlessworkflow/latest/index.html}
}

@misc{aws-step-functions,
  author      = {{AWS}},
  title       = {AWS step functions},
  year        = {2023},
note={https://aws.amazon.com/step-functions/}
}

@misc{airflow,
  author       = {{Apache Software Foundation}},
  title        = {Apache Airflow},
  year         = {2026},
  note         = {https://airflow.apache.org/}
}

@misc{azure-durable-functions,
  author      = {{Microsoft Azure}},
  title       = {What are Durable Functions?},
  year        = {2023},
note={https://learn.microsoft.com/en-us/azure/azure-functions/durable/durable-functions-overview}
}

@inproceedings{sebsflow,
author = {Schmid, Larissa and Copik, Marcin and Calotoiu, Alexandru and Brandner, Laurin and Koziolek, Anne and Hoefler, Torsten},
title = {SeBS-Flow: Benchmarking Serverless Cloud Function Workflows},
year = {2025},
isbn = {9798400711961},
OPTpublisher = {Association for Computing Machinery},
OPTaddress = {New York, NY, USA},
OPTurl = {https://doi.org/10.1145/3689031.3717465},
OPTdoi = {10.1145/3689031.3717465},
OPTabstract = {Serverless computing has emerged as a prominent paradigm, with a significant adoption rate among cloud customers. While this model offers advantages such as abstraction from the deployment and resource scheduling, it also poses limitations in handling complex use cases due to the restricted nature of individual functions. Serverless workflows address this limitation by orchestrating multiple functions into a cohesive application. However, existing serverless workflow platforms exhibit significant differences in their programming models and infrastructure, making fair and consistent performance evaluations difficult in practice. To address this gap, we propose the first serverless workflow benchmarking suite SeBS-Flow, providing a platform-agnostic workflow model that enables consistent benchmarking across various platforms. SeBS-Flow includes six real-world application benchmarks and four microbenchmarks representing different computational patterns. We conduct comprehensive evaluations on three major cloud platforms, assessing performance, cost, scalability, and runtime deviations. We make our benchmark suite open-source, enabling rigorous and comparable evaluations of serverless workflows over time. Implementation: https://github.com/spcl/serverless-benchmarks Artifact: https://github.com/spcl/sebs-flow-artifact},
booktitle = {ACM European Conference on Computer Systems (EuroSys)},
OPTpages = {902–920},
OPTnumpages = {19},
OPTkeywords = {benchmark, faas, function-as-a-service, orchestration, serverless, serverless DAG, workflow},
OPTlocation = {Rotterdam, Netherlands},
OPTseries = {EuroSys '25}
}

@inproceedings{faasflow,
author = {Li, Zijun and Liu, Yushi and Guo, Linsong and Chen, Quan and Cheng, Jiagan and Zheng, Wenli and Guo, Minyi},
title = {FaaSFlow: enable efficient workflow execution for function-as-a-service},
year = {2022},
isbn = {9781450392051},
OPTpublisher = {Association for Computing Machinery},
OPTaddress = {New York, NY, USA},
OPTurl = {https://doi.org/10.1145/3503222.3507717},
OPTdoi = {10.1145/3503222.3507717},
OPTabstract = {Serverless computing (Function-as-a-Service) provides fine-grain resource sharing by running functions (or Lambdas) in containers. Data-dependent functions are required to be invoked following a pre-defined logic, which is known as serverless workflows. However, our investigation shows that the traditional master-worker based workflow execution architecture performs poorly in serverless context. One significant overhead results from the master-side workflow schedule pattern, with which the functions are triggered in the master node and assigned to worker nodes for execution. Besides, the data movement between workers also reduces the throughput. To this end, we present a worker-side workflow schedule pattern for serverless workflow execution. Following the design, we implement FaaSFlow to enable efficient workflow execution in the serverless context. Besides, we propose an adaptive storage library FaaStore that enables fast data transfer between functions on the same node without through the database. Experiment results show that FaaSFlow effectively mitigates the workflow scheduling overhead by 74.6\% on average and data transmission overhead by 95\% at most. When the network bandwidth fluctuates, FaaSFlow-FaaStore reduces the throughput degradation by 23.0\%, and is able to multiply the utilization of network bandwidth by 1.5X-4X.},
booktitle = {ACM International Conference on Architectural Support for Programming Languages and Operating Systems (ASPLOS)},
OPTpages = {782–796},
OPTnumpages = {15},
OPTkeywords = {FaaS, graph partition, master-worker, serverless workflows},
OPTlocation = {Lausanne, Switzerland},
OPTseries = {ASPLOS '22}
}

@ARTICLE{kulkarni2025faaschar,
  author={Kulkarni, Varad and Reddy, Nikhil and Khare, Tuhin and Prasad, Abhinandan S. and Babu, Chitra and Simmhan, Yogesh},
  journal={IEEE Transactions on Parallel and Distributed Systems},
  title={Characterizing {FaaS} Workflows on Public Clouds: The Good, the Bad and the Ugly},
  year={2026},
  volume={37},
  number={6},
  pages={1312--1329},
  doi={10.1109/TPDS.2026.3678606}
}

@INPROCEEDINGS{xfbench,
  author={Kulkarni, Varad and Reddy, Nikhil and Khare, Tuhin and Mohan, Harini and Murali, Jahnavi and A, Mohith and B, Ragul and Balajee, Sanjai and S, Sanjjit and D, Swathika and S, Vaishnavi and V, Yashasvee and Babu, Chitra and Prasad, Abhinandan S. and Simmhan, Yogesh},
  booktitle={2024 IEEE 24th International Symposium on Cluster, Cloud and Internet Computing (CCGrid)},
  title={{XFBench}: A Cross-Cloud Benchmark Suite for Evaluating {FaaS} Workflow Platforms},
  year={2024},
  pages={543--556},
  doi={10.1109/CCGrid59990.2024.00067}
}

@article{burckhardt2022netherite,
  title={Netherite: Efficient execution of serverless workflows},
  author={Burckhardt, Sebastian and Chandramouli, Badrish and Gillum, Chris and Justo, David and Kallas, Konstantinos and McMahon, Connor and Meiklejohn, Christopher S and Zhu, Xiangfeng},
  journal={Proceedings of the VLDB Endowment},
  volume={15},
  number={8},
  pages={1591--1604},
  year={2022}
}

@article{rodrigues2022quickfaas,
  title={QuickFaaS: Providing Portability and Interoperability between FaaS Platforms},
  author={Rodrigues, Pedro and Freitas, Filipe and Sim{\~a}o, Jos{\'e}},
  journal={MDPI Future Internet},
  volume={14},
  number={12},
  pages={360},
  year={2022}
}

@misc{terraform,
  author={Terraform},
  title={Terraform: Infrastructure as Code},
  year={2022},
  note={https://www.terraform.io/}
}

@misc{serverless,
  author={Serverless},
  title={Serverless Framework},
  year={2022},
  note={https://www.serverless.com/}
}

@INPROCEEDINGS{xfaas-ccgrid,
  author={Khochare, Aakash and Khare, Tuhin and Kulkarni, Varad and Simmhan, Yogesh},
  booktitle={2023 IEEE/ACM 23rd International Symposium on Cluster, Cloud and Internet Computing (CCGrid)}, 
  title={XFaaS: Cross-platform Orchestration of FaaS Workflows on Hybrid Clouds}, 
  year={2023},
  volume={},
  number={},
  pages={498-512},
  doi={10.1109/CCGrid57682.2023.00053}}

@article{larcher2024baasless,
  author  = {Thomas Larcher and Philipp Gritsch and Stefan Nastic
             and Sashko Ristov},
  title   = {{BaaSLess}: Backend-as-a-Service ({BaaS})-Enabled
             Workflows in Federated Serverless Infrastructures},
  journal = {IEEE Transactions on Cloud Computing},
  volume  = {12},
  number  = {4},
  pages   = {1088--1102},
  year    = {2024},
  doi     = {10.1109/TCC.2024.3439268}
}

@article{zhu2024workflow,
  author  = {Kaige Zhu and Zhenjiang Zhang and Sherali Zeadally
             and Feng Sun},
  title   = {Learning to Optimize Workflow Scheduling for an
             Edge--Cloud Computing Environment},
  journal = {IEEE Transactions on Cloud Computing},
  volume  = {12},
  number  = {3},
  pages   = {897--912},
  year    = {2024},
  doi     = {10.1109/TCC.2024.3408006}
}

@article{szalay2023realtimefaas,
  author  = {M{\'a}rk Szalay and P{\'e}ter M{\'a}tray and L{\'a}szl{\'o} Toka},
  title   = {Real-Time {FaaS}: Towards a Latency Bounded Serverless Cloud},
  journal = {IEEE Transactions on Cloud Computing},
  volume  = {11},
  number  = {2},
  pages   = {1636--1650},
  year    = {2023},
  doi     = {10.1109/TCC.2022.3151469}
}

@INPROCEEDINGS{agentfaas-ipdpsw,
  author={Tokal, Shiva Sai Krishna Anand and Jha, Vaibhav and Eswaran, Anand and Jayachandran, Praveen and Simmhan, Yogesh},
  booktitle={2025 IEEE International Parallel and Distributed Processing Symposium Workshops (IPDPSW)}, 
  title={Towards Orchestrating Agentic Applications as FaaS Workflows}, 
  year={2025},
  volume={},
  number={},
  pages={1003-1010},
  doi={10.1109/IPDPSW66978.2025.00156}}

@inproceedings{xfagent,
  author    = {Varad Kulkarni and Vaibhav Jha and Nikhil Reddy and
               Anand Eswaran and Praveen Jayachandran and
               Yogesh Simmhan},
  title     = {{XFAGENT}: Automating Multi-Cloud Deployment of
               Agentic Workflows on {FaaS} Platforms},
  booktitle = {Proceedings of the IEEE/ACM International Symposium
               on Cluster, Cloud and Internet Computing},
  year      = {2026}
}

\clearpage

\section{Supplementary Experimental Results}
\label{app:supplementary-results}

The main paper already presents the complete figures for single-region
placement, multi-region placement, joint fusion and placement, and the
comparison with exhaustive enumeration. This appendix reports only
additional scalability results that are not shown in the main paper.

\subsection{XFBench Experiment Configurations}
\label{app:xfbench-details}
We use the four application workflows from XFBench~\cite{xfbench}: Graph (5 nodes, fan-out/fan-in), Text (25 nodes, 10 parallel branches), Math (15 nodes, nested fan-outs), and Image (9 nodes, DNN inference pipeline). Each workflow is evaluated across three payload sizes - small, medium, and large - and three static request rates (1, 4, and 8 RPS). Three dynamic request traces are also included: Sawtooth(S), a bursty pattern that ramps up and drops to zero repeatedly; Step(T), a gradually increasing and decreasing load; and Alibaba(A), sourced from a real-world serverless execution trace. Together these cover a wide range of compute, communication, and load variability patterns representative of real FaaS deployments.

\subsection{Use of Estimates for Latency Prediction}
\label{app:lat-pred}

\begin{figure}[t!]
\centering%
  \subfloat[Payload Size Varies]{
     \includegraphics[width=0.89\columnwidth]{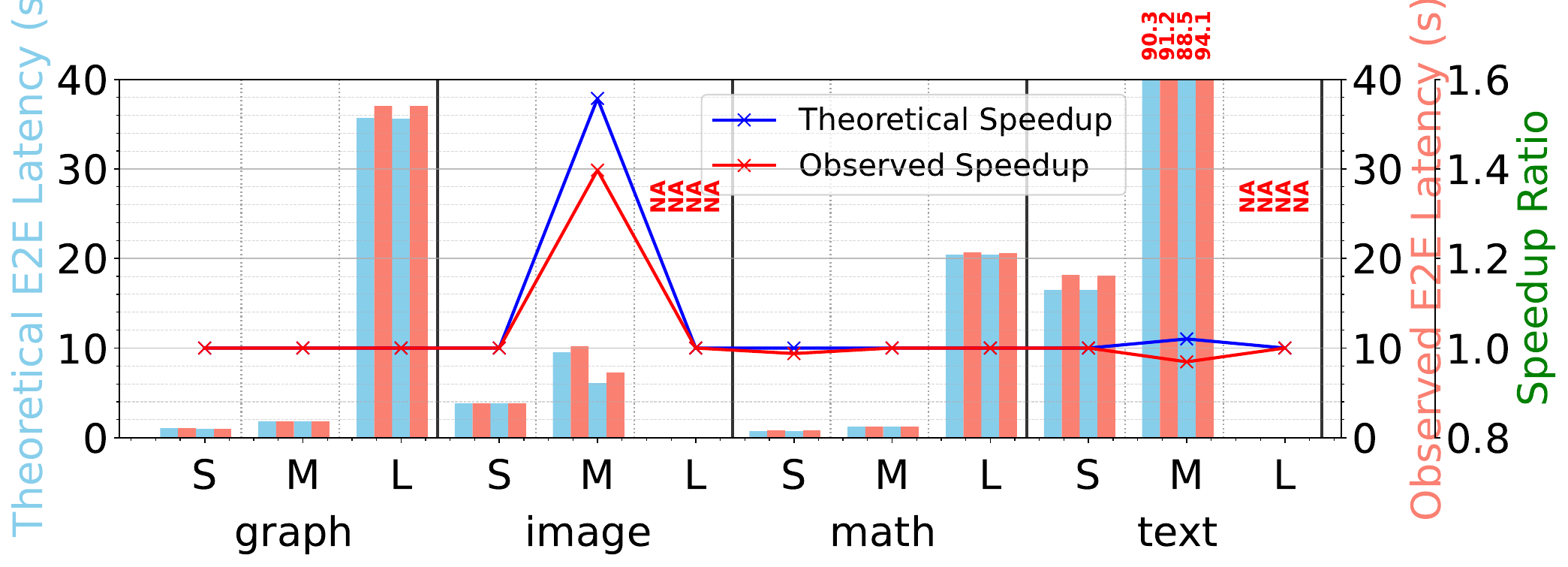}
     \label{fig:jpdc-mmc-payload-app}
  }\\
  \subfloat[RPS Varies]{
    \includegraphics[width=0.89\columnwidth]{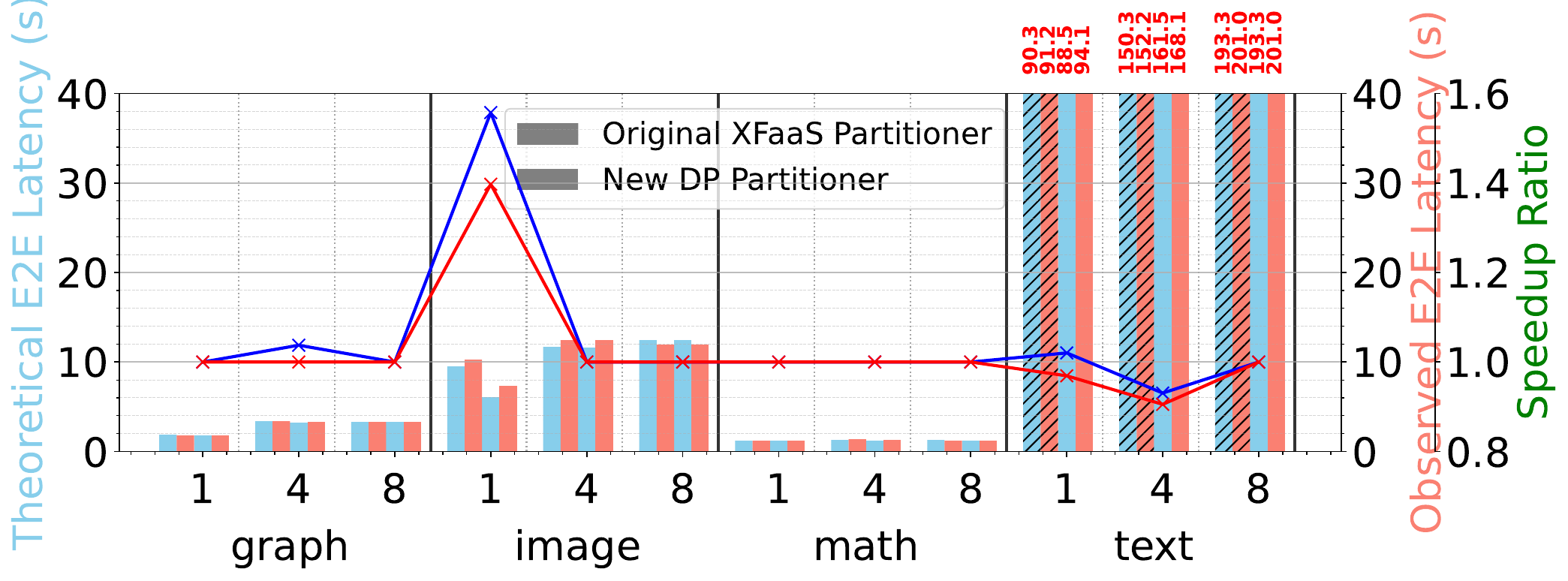}
     \label{fig:jpdc-mmc-rps-app}
  }\\
  \subfloat[Dynamism varies]{
    \includegraphics[width=0.99\columnwidth]{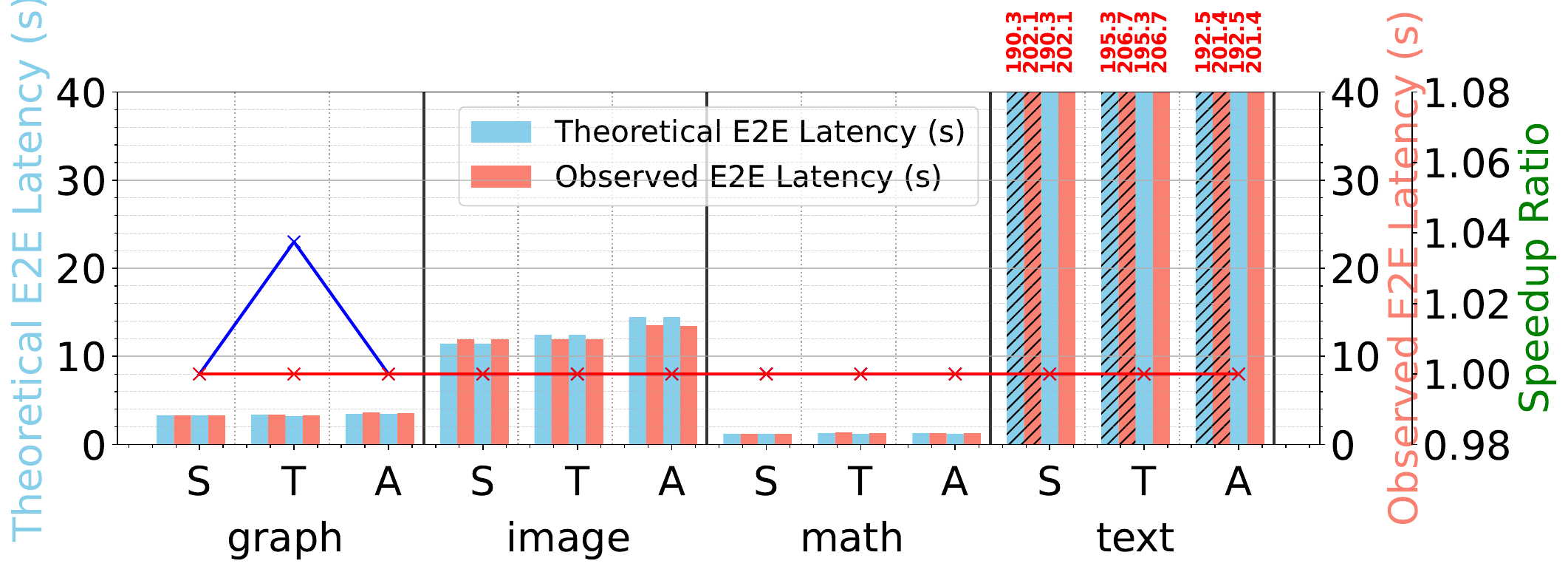}
     \label{fig:jpdc-mmc-dynamism-app}
  }
\caption{Predicted and observed end-to-end latency for the single-cut planner and placement DP under varying (a) payload size, (b) static request rate, and (c) dynamic request traces.} \label{fig:app-predicted-observed}

\end{figure}

Fig.~\ref{fig:app-predicted-observed} compares the profile-based latency estimates with the observed latency of the deployed plans. The estimates generally capture the relative trends between the single-cut planner and placement DP, although absolute errors remain because cloud-runtime, queueing, and network variability are not fully represented by the additive model. For the Image workflow with a medium payload, the model predicts $9.5$~s for the best single-cut plan and $6.1$~s for the Azure--AWS--Azure plan; the corresponding observed latencies are $10.2$~s and $7.3$~s. Therefore, the model preserves the ordering required to select the lower-latency plan in this representative case.

\subsection{DP-Only Planner Scalability}
\label{app:dp-only-scaling}

\begin{figure}[t]
\centering
\subfloat[Varying $N$ with $K=1024$]{
  \includegraphics[width=0.7\columnwidth]
    {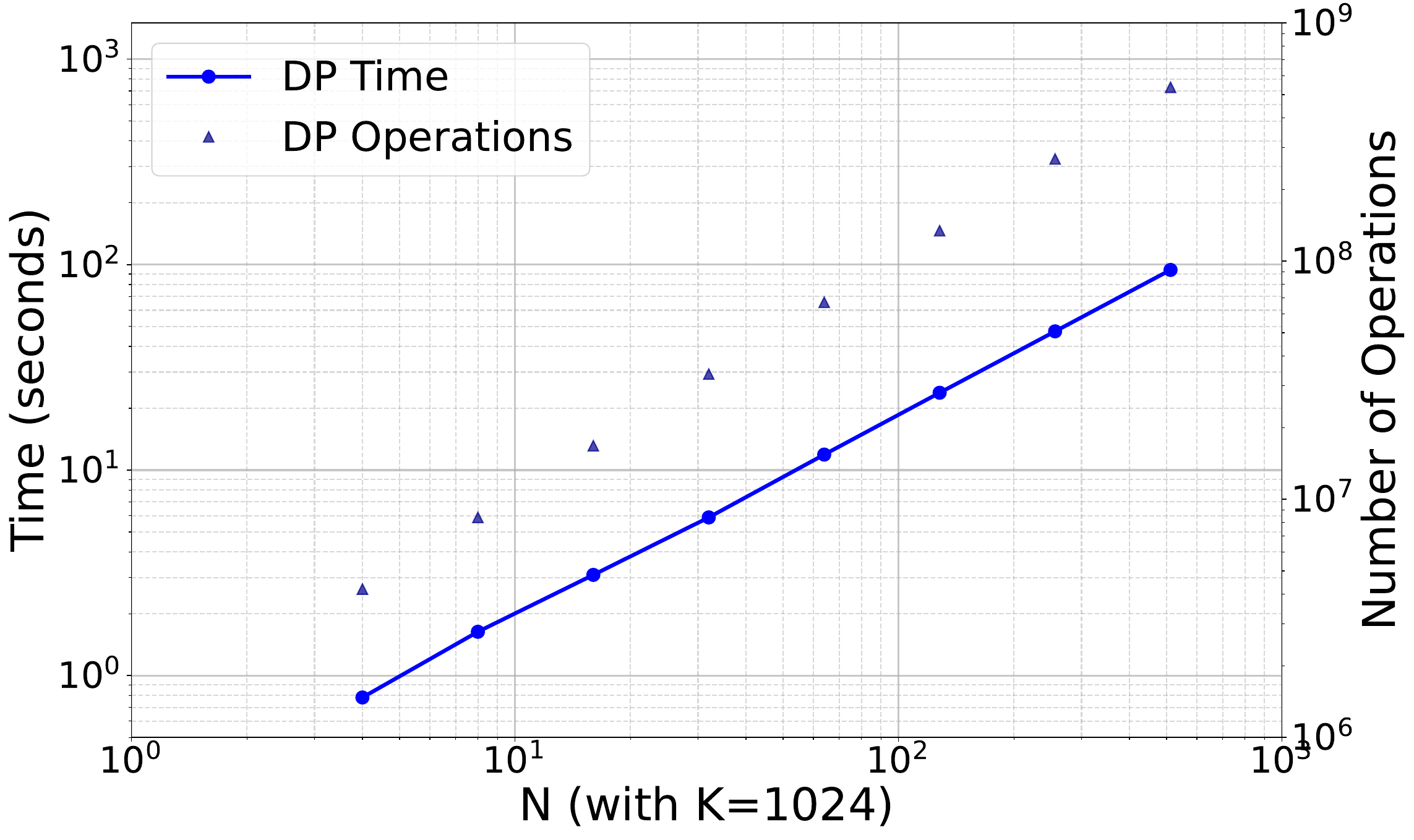}
  \label{fig:jpdc-dp-scaling-1}
}\\
\subfloat[Varying $K$ with $N=4$]{
  \includegraphics[width=0.7\columnwidth]
    {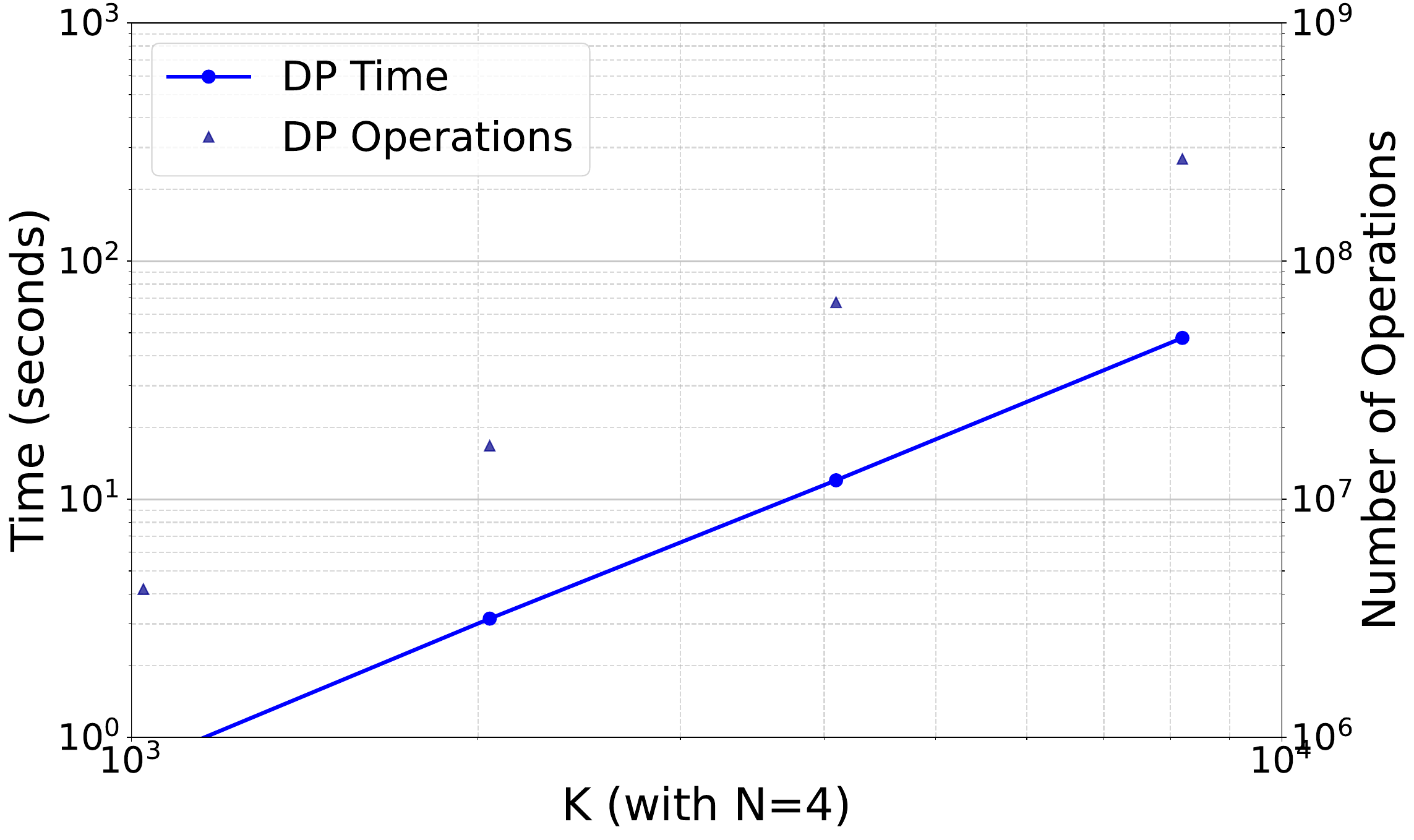}
  \label{fig:jpdc-dp-scaling-2}
}
\caption{DP-only placement-planner scalability under synthetic stress tests derived from measured profiles: (a) varying workflow units $N$ with $K=1024$, and (b) varying deployment targets $K$ with $N=4$. The additional series reports the number of evaluated DP transitions. Runtime grows approximately linearly with $N$ and quadratically with $K$.}
\label{fig:dp-vs-brute-appendix}
\end{figure}

The main evaluation compares the placement DP with exhaustive
enumeration for tractable values of $N$ and $K$
(Fig.~\ref{fig:dp-vs-brute}). We additionally evaluate the placement
DP at larger dimensions to verify the growth predicted by its
$\mathcal{O}(NK^2)$ complexity in Fig.~\ref{fig:dp-vs-brute-appendix}.
Inputs beyond the dimensions of the measured workflows are generated by cyclically replicating measured execution and transfer profiles. These are synthetic planner stress tests derived from real profiles; they do not represent deployments with thousands of distinct cloud targets.

With $N=4$, the planner completes in approximately $0.78$~s even at $K=1024$, far more deployment targets than expected in practice. Runtime rises to $47.6$~s at $K=8192$. With $K=1024$, runtime increases from approximately $0.78$~s at $N=4$ to $94.3$~s at $N=512$. These results confirm the expected linear dependence on $N$ and quadratic dependence on $K$; the largest runtimes correspond to synthetic dimensions rather than anticipated \XF deployments.

\takeaway{Placement-DP runtime grows approximately linearly with the
number of workflow units.}
With $K=1024$, increasing $N$ from 4 to 512 raises the planner runtime
from approximately 0.78~s to 94.3~s
(Fig.~\ref{fig:jpdc-dp-scaling-1}). Doubling $N$ approximately doubles
the number of evaluated transitions and the planner runtime, consistent
with the linear dependence on $N$.

\takeaway{Placement-DP runtime grows approximately quadratically with
the number of deployment targets.}
With $N=4$, increasing $K$ from 1024 to 2048, 4096, and 8192 raises the
runtime from approximately 0.78~s to 3.15~s, 12.0~s, and 47.6~s,
respectively (Fig.~\ref{fig:jpdc-dp-scaling-2}). This trend is
consistent with the quadratic dependence on $K$.

These experiments validate the expected planner complexity. In
practical deployments, the number of eligible provider-region targets
is substantially smaller than the largest synthetic values considered
here.

\section{Prior Placement and Fusion Results}
\label{app:legacy}

Our preliminary IEEE/ACM CCGrid article~\cite{xfaas-ccgrid} introduced a two-sub-DAG placement
heuristic and a greedy fusion method for workflows deployed across AWS
and Azure~\cite{xfaas-ccgrid}. This appendix retains the earlier results
that complement the generalized dynamic programming algorithms
presented in Sec.~\ref{sec:optimization}. The detailed AWS and Azure
platform characterization is reported separately
~\cite{kulkarni2025faaschar} and is not repeated here.

\subsection{Prior Methods}
\label{app:legacy-methods}

The earlier placement method enumerates each admissible bipartition of
the workflow and evaluates the two assignments of the resulting
sub-DAGs to AWS and Azure. It selects the feasible placement with the
lowest estimated latency, subject to function-pinning and provider
constraints. This approach is limited to two sub-DAGs. In contrast,
Algorithm~\ref{alg:dp-placement} places $N$ ordered units across $K$
deployment targets and can generate more than two sub-DAGs or return
to a previously selected target.

The earlier fusion method greedily ranks admissible fusion candidates
using the ratio between their estimated latency benefit and cost
increase. It iteratively selects candidates that satisfy a
user-defined cost threshold. In contrast,
Algorithm~\ref{alg:dp-fusion-placement} jointly considers admissible
fusion intervals, deployment targets, and discretized budget states.
The complete legacy algorithms are available in the preliminary
article~\cite{xfaas-ccgrid}; we summarize their principal empirical
results below.

\subsection{Prior Workflow Placement}
\label{app:legacy-placement}

\begin{figure*}[t]
\centering
\subfloat[Smart Grid DAG]{
  \includegraphics[width=0.65\textwidth]
    {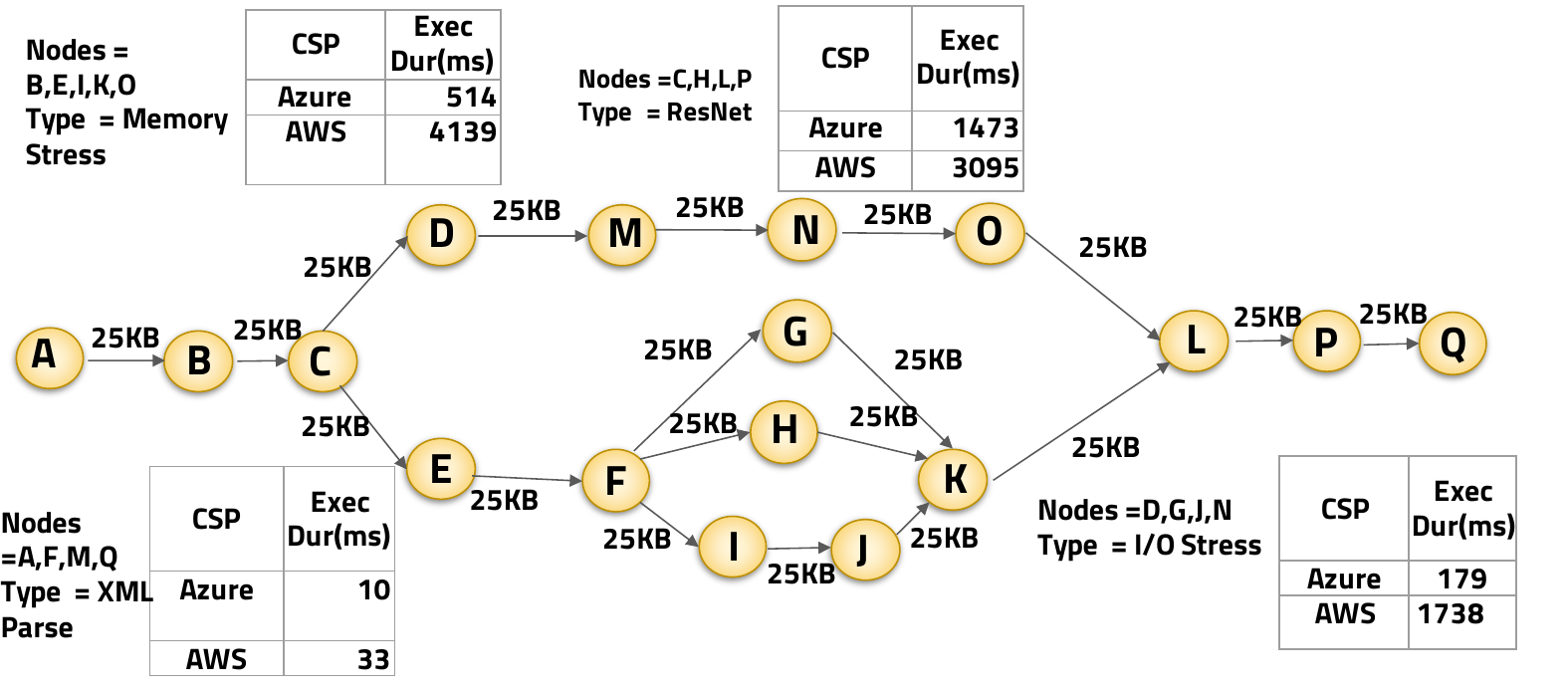}
  \label{fig:legacy-smart-grid-dag}
}\\
\qquad
\subfloat[Dumbbell DAG]{
  \includegraphics[width=0.5\textwidth]
    {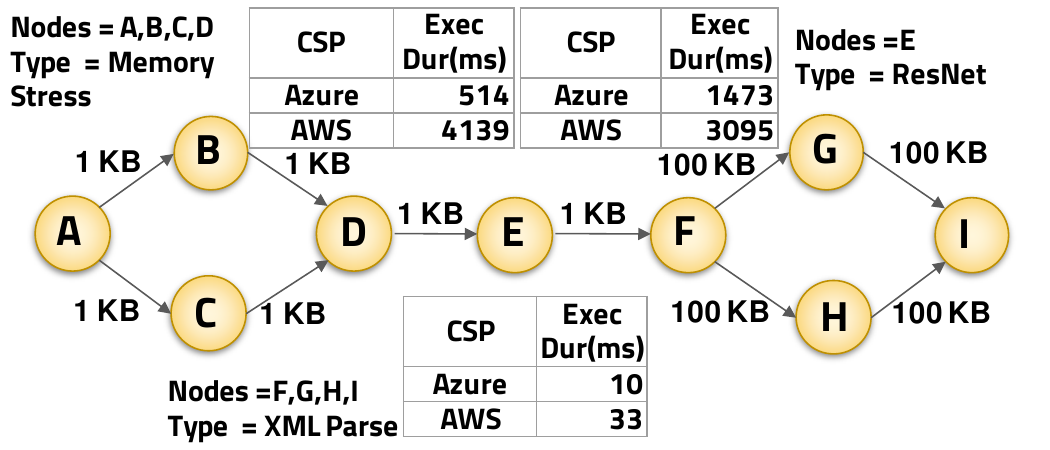}
  \label{fig:legacy-dumbbell-dag}
}
\caption{DAGs of the Smart Grid and Dumbbell workflows used in the
legacy placement and fusion experiments~\cite{xfaas-ccgrid}.}
\label{fig:legacy-dags}
\end{figure*}

We evaluated the earlier placement method using the Smart Grid and
Dumbbell workflows shown in Fig.~\ref{fig:legacy-dags}. Their
structures are derived from representative dataflow patterns and
contain memory-intensive, compute-intensive, XML-processing, and
I/O-intensive functions. The experiments evaluate every valid
two-sub-DAG placement together with AWS-only and Azure-only execution.

\begin{figure}[h]
\centering
\subfloat[Smart Grid]{
  \includegraphics[width=0.47\columnwidth]
    {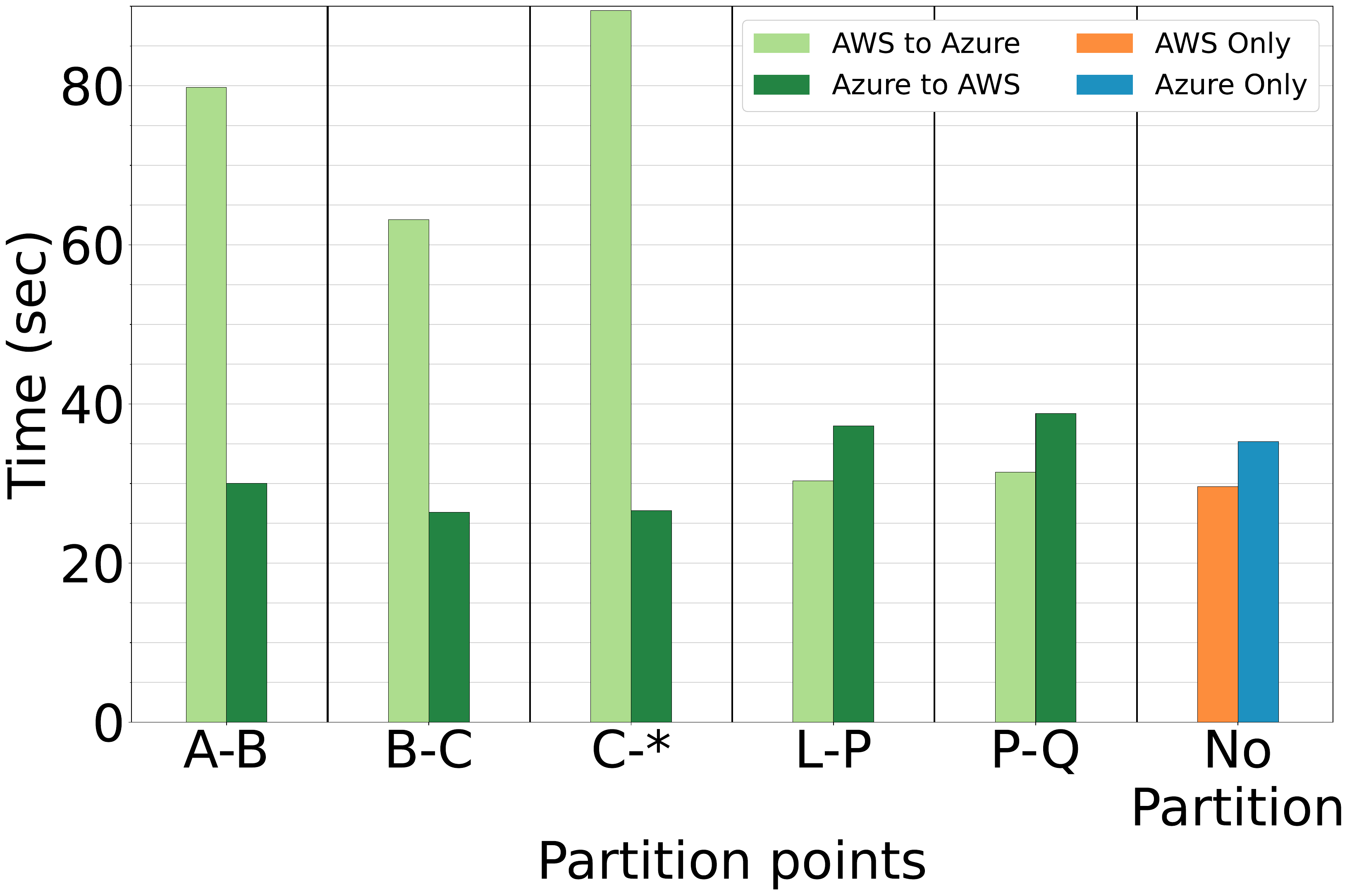}
  \label{fig:legacy-smartgrid-placement}
}
\hfill
\subfloat[Dumbbell]{
  \includegraphics[width=0.47\columnwidth]
    {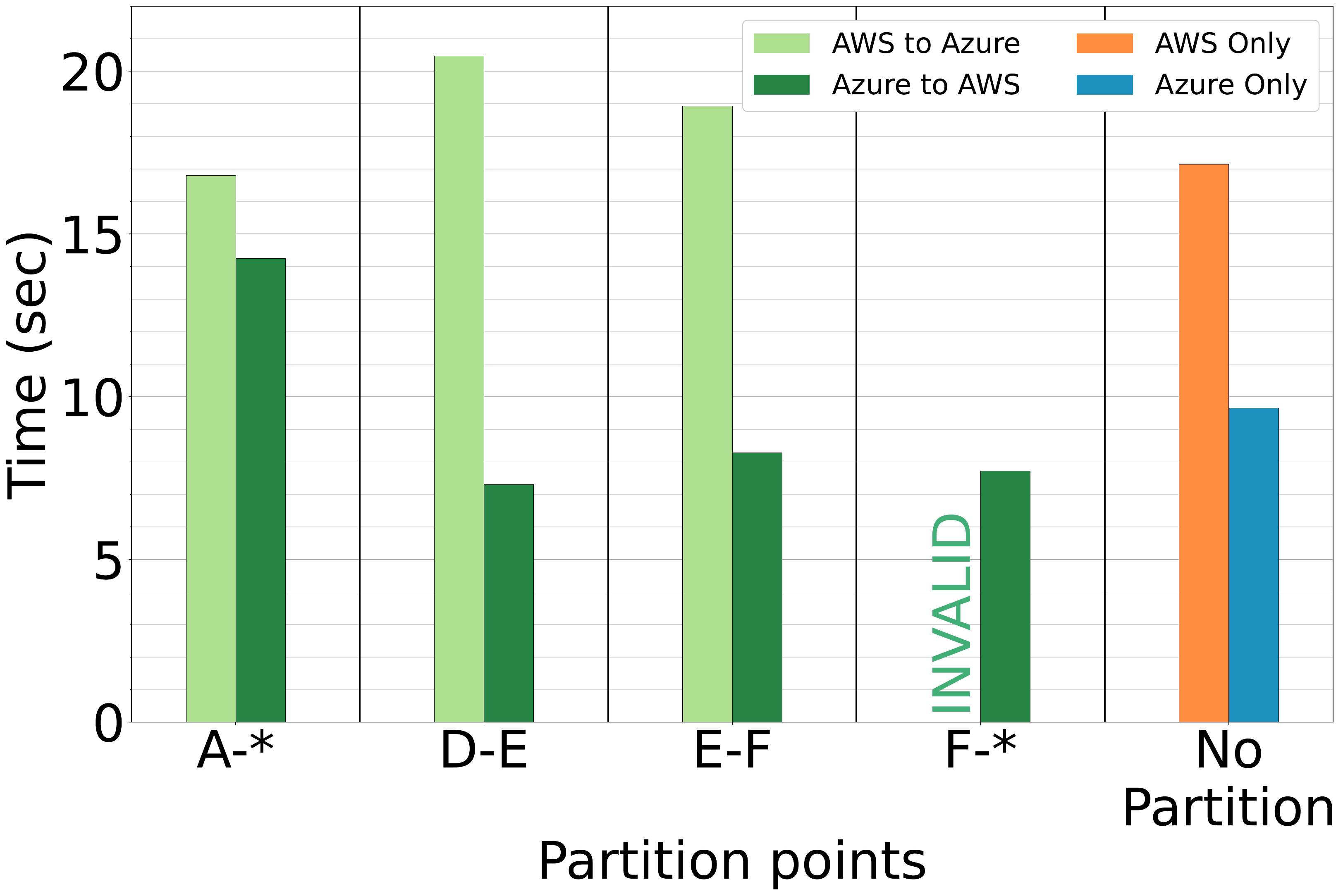}
  \label{fig:legacy-dumbbell-placement}
}
\caption{Observed end-to-end latency for the legacy two-sub-DAG
placement alternatives. The final bars in each panel report AWS-only
and Azure-only execution. Cross-cloud labels identify the workflow
boundary and the provider assigned to each sub-DAG.}
\label{fig:legacy-placement}
\end{figure}

\takeaway{Cross-cloud execution can outperform either single-cloud
deployment even when the workflow is restricted to two sub-DAGs.}
For the Dumbbell workflow, the best cross-cloud placement has a median
latency of 7.3~s, compared with 9.6~s for Azure-only and 17.1~s for
AWS-only execution. This is a reduction of approximately 24\% and
57\%, respectively. The placement executes the memory-intensive prefix
on Azure before transferring execution to AWS for the suffix with
frequent workflow transitions
(Fig.~\ref{fig:legacy-dumbbell-placement}).

For the Smart Grid workflow, the best cross-cloud placement reduces
latency by approximately 13.3\% relative to Azure-only execution and
25.7\% relative to AWS-only execution
(Fig.~\ref{fig:legacy-smartgrid-placement}). These results establish
the original motivation for exploiting complementary provider
behavior.

\takeaway{The legacy planner identifies useful placements and respects
constraints, but cannot represent placements with multiple
cross-target boundaries.}
For the Dumbbell workflow, the legacy planner selects an
Azure-to-AWS placement at the E--F boundary with an observed latency of
8.27~s, compared with the empirically best value of 7.30~s. It also
excludes placements that violate function-pinning or provider payload
constraints. However, it cannot represent a plan such as
Azure--AWS--Azure. The Image-workflow result in
Sec.~\ref{sec:single-region-placement} demonstrates the value of the
generalized placement DP, which generates three sub-DAGs and improves
latency relative to every feasible two-sub-DAG plan.

\subsection{Prior Greedy Fusion}
\label{app:legacy-fusion}

The legacy fusion experiments execute the Smart Grid workflow entirely
on AWS or Azure. The greedy method fuses linear functions and
admissible fork--join regions when their estimated latency benefit
satisfies the user-defined cost threshold.

\begin{figure}[h]
\centering
\subfloat[Impact on latency]{
  \includegraphics[width=0.3\columnwidth]
    {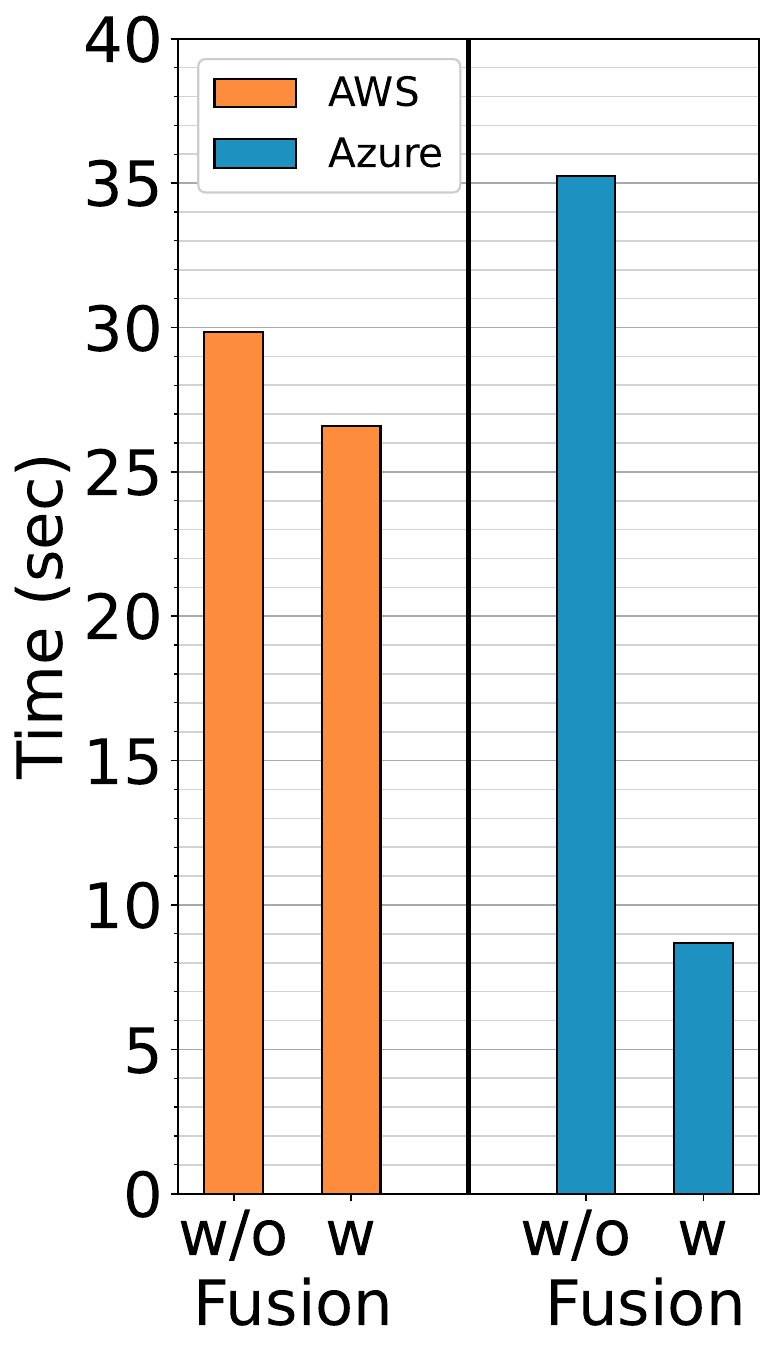}
  \label{fig:legacy-fusion-latency}
}
\hfill
\subfloat[Modeled cost--latency trajectory]{
  \includegraphics[width=0.5\columnwidth]
    {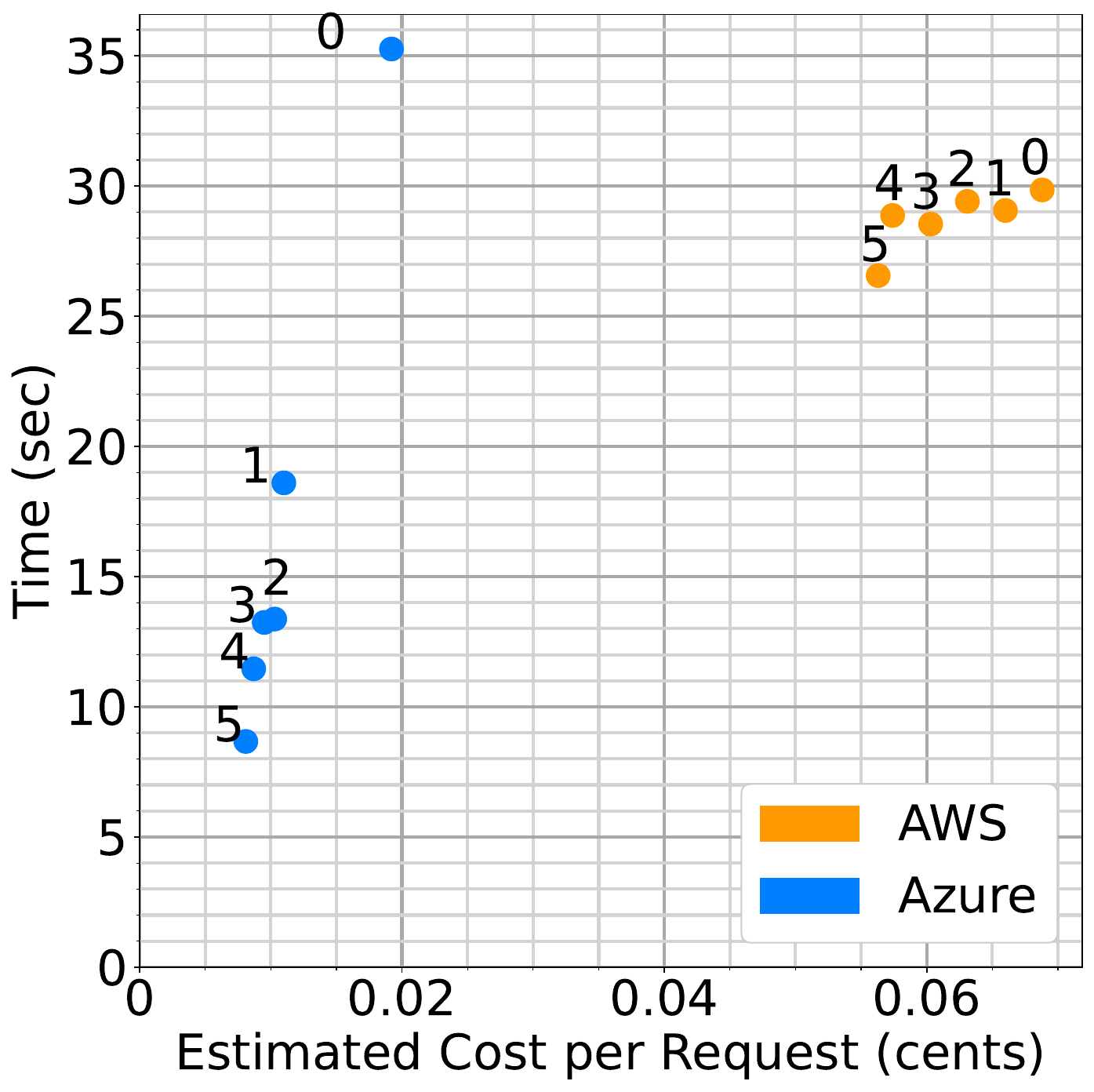}
  \label{fig:legacy-fusion-cost}
}
\caption{Legacy greedy-fusion results for the Smart Grid workflow.
Labels in (b) indicate successive fusion decisions. These Azure
experiments use the default Durable Functions storage provider
~\cite{xfaas-ccgrid}.}
\label{fig:legacy-fusion-results}
\end{figure}

\takeaway{Greedy fusion can reduce both latency and modeled cost when
workflow-transition overhead dominates.}
On AWS, fusion reduces end-to-end latency from 29.85~s to 26.59~s. On
the evaluated Azure configuration, it reduces latency to 8.67~s by
removing a larger fraction of the inter-function coordination overhead
(Fig.~\ref{fig:legacy-fusion-latency}).

The corresponding modeled cost decreases from 0.068 to 0.056 cents per
invocation on AWS and from 0.019 to 0.0081 cents per invocation on
Azure (Fig.~\ref{fig:legacy-fusion-cost}). These reductions result from
fewer function invocations, workflow transitions, and intermediate
storage operations.

\takeaway{Fusion may increase cost when a high-memory tier applies to
a long fused execution.}
When the execution durations of the Smart Grid functions are increased
by $100\times$, the modeled AWS cost increases from 2.08 to 2.25 cents
per invocation after fusion. This behavior motivates the budget-aware
joint DP in the main paper, which evaluates fusion and placement
together instead of selecting fusion candidates greedily.

The legacy Azure results use its default Durable Functions storage
provider, whereas the main evaluation uses Netherite. We therefore
retain them as historical and complementary evidence, rather than
comparing their absolute latencies directly with the new XFBench
results.

\end{document}